\documentclass[aps,prb,reprint]{revtex4-1}
\usepackage{graphicx}
\usepackage{url}
\usepackage{dcolumn}
\usepackage{bm}
\usepackage{epsfig}
\usepackage{braket}
\usepackage{amsmath}
\usepackage{amsthm}
\usepackage{amssymb}
\usepackage{amsbsy}
\usepackage{amsfonts}

\usepackage{tikz} 

\usepackage{subfigure}

\InputIfFileExists{hexpic.tex}{}{}
\usetikzlibrary{shapes.geometric}
\providecommand{\dimerhex}[2][0.4cm]{%
  \begin{tikzpicture}[baseline=(base)]
    \coordinate (base) at (0,0.07);
    \node[regular polygon,regular polygon sides=6,
      minimum size=#1,rotate=30,inner sep=0pt]
      (h) at (0,0.13) {};
    \draw[line width=0.3pt,line cap=round]
      (h.corner 1)--(h.corner 2)--(h.corner 3)--
      (h.corner 4)--(h.corner 5)--(h.corner 6)--cycle;
    \foreach \a/\b in {#2}{%
      \draw[line width=1.2pt,line cap=round]
        (h.corner \a)--(h.corner \b);
    }
  \end{tikzpicture}%
}

\providecommand{\hexolsm}{\;\dimerhex{2/3,4/5,6/1}\;}
\providecommand{\hexorsm}{\;\dimerhex{1/2,3/4,5/6}\;}
\providecommand{\hexlack}{\;\dimerhex{2/3,4/5}\;}
	
\begin{document}

\usetikzlibrary{decorations.markings}

\title{
Finite temperature phase diagram of the transverse-field J1–J2 Ising model on a triangular lattice
}

\author{Shuntaro Otake}
\author{Chisa Hotta}

\affiliation{
Department of Basic Science, The University of Tokyo,
Meguro-ku, Tokyo, Japan
}

\date{December 15, 2026}

\begin{abstract}
We investigate the finite-temperature phase diagram of the geometrically frustrated triangular-lattice transverse-field $J_1$--$J_2$ Ising model using quantum Monte Carlo simulations. 
We identify clock-ordered, stripe-ordered, and Berezinskii--Kosterlitz--Thouless (BKT) phases, 
and reveal an extended first-order transition region separating the clock and BKT phases from the stripe phase. 
In contrast to the counterpart Heisenberg models on triangular lattices, 
no intervening quantum spin-liquid phase emerges in this region. 
By mapping the spin model onto an extended quantum dimer model, 
we show that the additional potential terms induced by $J_2$ favor staggered dimer order and suppress 
the formation of a spin-liquid phase. 
By extending the Anderson-bound analysis, the robustness of the stripe order is proven 
down to small $J_2$ close to the first-order phase boundary. 
We compare the temperature dependence of the specific heat with experimental data for TmZn$_2$GaO$_5$ 
and find very good agreement when the model parameters 
are chosen near the clock-to-paramagnetic phase boundary.
\end{abstract}

\maketitle

\section{Introduction}

Realizing frustrated quantum magnets in materials provides a canonical platform for studying phase transitions and emergent exotic phases beyond the conventional Landau paradigm.
In particular, materials composed of triangular structural units, which form kagome and triangular lattices,
have long been a focus of research aimed at elucidating quantum spin liquids (QSLs).
Representative examples include ZnCu$_3$(OH)$_6$Cl$_2$ on the kagome lattice\cite{Mendels2007} and 
YbMgGaO$_4$\cite{Li2015,Li2015-2} on the triangular lattice. 
Although these materials remain promising candidates for QSLs, they often suffer from substantial disorder or impurity effects,
which complicate experimental investigations. 

\suppressfloats[t]
\begin{figure}[t]
    \centering
    \includegraphics[width=\columnwidth]{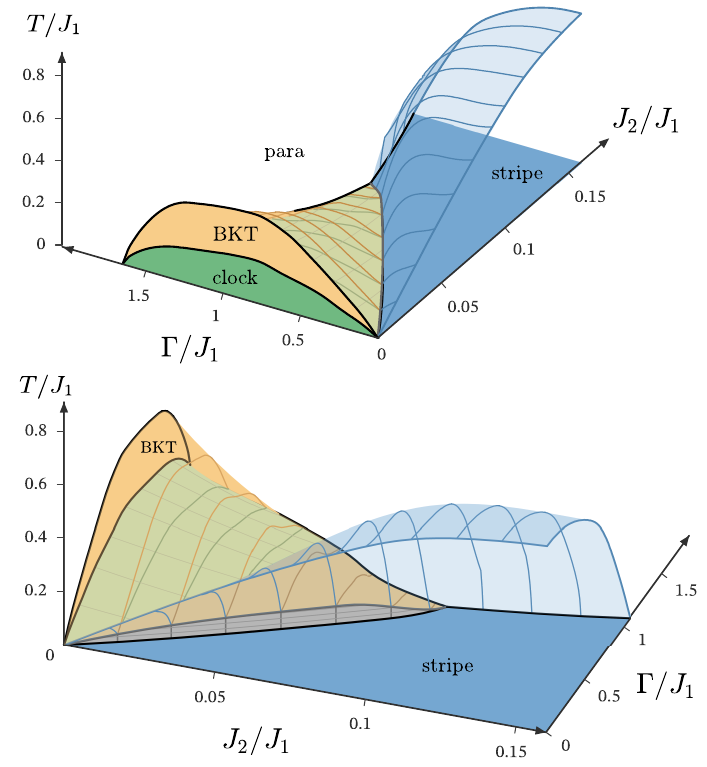}
    \caption{%
    Finite temperature phase diagram of the transverse $J_1$-$J_2$ Ising model on a triangular lattice based on our QMC calculation. 
    The clock and BKT phases face the stripe phase via a first-order transition plane shown in the bottom panel in gray. 
    Consinstency with the $J_2=0$ dome~\cite{Isakov2003Interplay} and the $\Gamma=0$ stripe boundary
    ~\cite{Rastelli2005TriangularIsing,Smerald2016Topological} are retained. 
    }
    \label{fig:phase3d}
\end{figure}

There is another series of rare-earth magnets, $A$YbSe$_2$ with alkali-metal ions $A=$ Cs, K, and Na,
serving as candidate materials in the vicinity of a QSL phase\cite{Dai2021,Scheie2023,Ranjith2019,Zhang2021,Cheng2024,Annaberdiyev2023} 
relevant to the spin-1/2 $J_1$-$J_2$ Heisenberg model on the triangular lattice\cite{Pocs2021,Villanova2023}. 
Indeed, theoretical studies have predicted a QSL phase in the parameter range $0.07\le J_2/J_1 \le 0.16$,
between the $120^\circ$ N\'eel and stripe-ordered phases
\cite{Kaneko2014GaplessSpinLiquid,ZhuWhite2015SpinLiquid,Hu2015CompetingSpinLiquids}.
Subsequent studies have provided evidence for a Dirac spin liquid\cite{Hu2019DiracSpinLiquid,Wietek2024QED3,Budaraju2025Monopoles}.
However, more recent calculations have identified competing low-energy states with distinct spin correlations and excitation spectra, leaving the nature of the intermediate phase under debate\cite{Jiang2026CompetingStates,Kovalska2026Quasidegenerate}.
\par
Recently, several Tm-based triangular-lattice oxides, TmMgGaO$_4$, TmZn$_2$GaO$_5$, and TmZnGaO$_4$,
have been reported\cite{Cevallos2018TmMgGaO4,Liu2020IntrinsicIsing,Shen2019TmMgGaO4,Ennis2026TmZn2GaO5,Li2026TmZnGaO4}.
In these materials, Tm$^{3+}$ ions form two-dimensional triangular layers.
The magnetic properties originate from the low-energy crystal-field states of the $4f^{12}$ ions,
whose effective degrees of freedom are described by pseudospin-1/2 variables\cite{Shen2019TmMgGaO4}.
The non-Kramers nature of Tm$^{3+}$ allows the crystal-field doublet to be split by 
local symmetry-breaking perturbations, 
which gives rise to an effective transverse field acting on the pseudospins, in addition to the Ising interactions between them. 
Nuclear magnetic resonance measurements\cite{Hu2020BKTEvidence} and neutron scattering experiments\cite{Dun2021NeutronKT} 
have provided evidence for a Berezinskii--Kosterlitz--Thouless (BKT) phase, 
consistent with theoretical predictions on the transverse Ising triangular lattice antiferromagnet
\cite{Isakov2003Interplay,Li2020KTMelting}. 
Importantly, the effective models proposed for TmMgGaO$_4$ and TmZn$_2$GaO$_5$ include both nearest-neighbor ($J_1$)
and next-nearest-neighbor ($J_2$) interactions\cite{Shen2019TmMgGaO4,Li2020PartialUUD}. 
\par
Given that QSL phases have also been reported in the easy-axis $J_1$-$J_2$ XXZ model
\cite{Gallegos2025EasyAxis} and in the triangular-lattice $J_1$-$J_2$ Ising antiferromagnet
coupled to a single quantized cavity mode\cite{Mann2025CavitySpinLiquids},
the role of quantum fluctuations induced by the transverse field in the $J_1$-$J_2$ Ising model warrants
further investigation. 
At zero temperature, quantum Monte Carlo (QMC) studies have examined 
the competition between clock and stripe order in a weak transverse field\cite{Zhou2023QuantumTricriticality}.  
However, thus far, the phase diagram across the competing clock, BKT, and stripe regions 
has been partially clarified only at the mean-field or semi-classical level\cite{Ennis2026TmZn2GaO5}.
In particular, how magnetic orders with different spatial periods compete in the presence of quantum fluctuations and at finite temperatures remains an open question.

\par
In this work, we determine the finite-temperature phase diagram of
the triangular-lattice $J_1$-$J_2$ Ising antiferromagnet using the QMC method.
Figure~\ref{fig:phase3d} shows how the clock, BKT, and stripe regions fit together.
The model exhibits a three-sublattice based clock order\cite{Moessner2000FrustratedIsing}, induced by a finite transverse field
to the Ising $J_1$ antiferromagnet through the order-by-disorder mechanism\cite{}.
Previous mean-field study shows that a large next nearest neighbor $J_2$ stabilizes the stripe phase\cite{Ennis2026TmZn2GaO5}.
We find that the clock and stripe phases are substantially suppressed compared with their mean-field counterparts.
We also identify an intriguing first-order transition between the stripe and clock/BKT phases
that vastly extends to finite temperatures, accompanied by a variety of metastable states, including states with complex domain-wall structures.
We map the model onto a quantum dimer model with additional potential terms arising from $J_2$,
and analytically show the absence of a QSL.
A direct comparison of our numerical results with the experimental specific heat leads us
to revise the model parameters toward smaller transverse fields than previously reported for TmZn$_2$GaO$_5$\cite{Ennis2026TmZn2GaO5},
while yielding excellent agreement with the experimental data.


\section{Model and Phase diagram}

\begin{figure*}[tp]
    \centering
    \includegraphics[width=\textwidth]{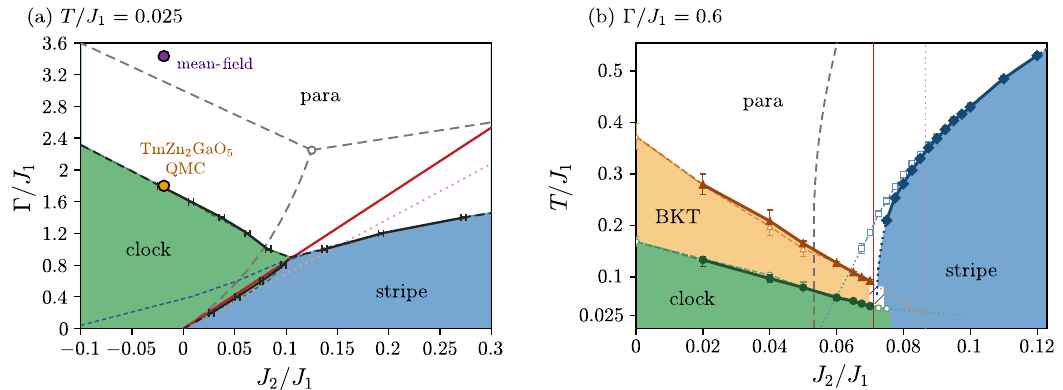}
    \caption{%
    Finite-temperature phase diagram of the transverse-field $J_1$--$J_2$ Ising model. 
    Black solid lines with the data points are the phase boundaries determined by QMC,
    and broken lines are from the mean-field analysis (see Appendix A). 
    Red solid lines are the lower bound of the stripe phase obtained analytically
    from the quantum dimer model in Sec.\ref{sec:dimer_model}.
    (a) $J_2$-$\Gamma$ plane at $T/J_1=0.025$ are obtained for $L=48$
    and (b) $J_2$-$T$ plane at $\Gamma/J_1=0.6$ by the combination with finite-size scaling.
    Yellow bullet marks the parameter for TmZn$_2$GaO$_5$ determined by comparing our specific heat
    with the experimental data (Fig.~\ref{fig:tmzn_heat_capacity}),
    and the purple bullet is the one reported in Ref.[\onlinecite{Ennis2026TmZn2GaO5}].
    In panel (b) we show open symbols as the boundary determined from the clock or stripe
    initial states, and the solid line from the random initial state.
    The hatched region has competing metastable states with stripe domains
    characterizing the first-order phase transition.
}
    \label{fig:phase1}
\end{figure*}

\subsection{Model and method}

We consider a transverse Ising Hamiltonian on a triangular lattice given as
\begin{equation}
\mathcal{H}
=J_1\sum_{\langle i,j\rangle}\sigma_i^z\sigma_j^z
+J_2\sum_{\langle\!\langle i,j\rangle\!\rangle}
\sigma_i^z\sigma_j^z
-\Gamma\sum_i\sigma_i^x ,
\label{eq:hamiltonian}
\end{equation}
where $\sigma_i^\alpha$ is the $\alpha=x,y,z$ component of Pauli spin on site $i$,
and the summation, $\langle i,j\rangle$ and
$\langle\!\langle i,j\rangle\!\rangle$, run over nearest-neighbor
and next-nearest-neighbor pairs of sites, respectively.
We take the antiferromagnetic coupling $J_1=1$ as the unit of energy and vary the transverse field
$\Gamma$, the next-nearest-neighbor interaction $J_2$, and the temperature $T$
to map out the phase diagram in this parameter space [Fig.~\ref{fig:phase3d}].

\begin{figure}[tp]
    \centering
    \includegraphics[width=\columnwidth]{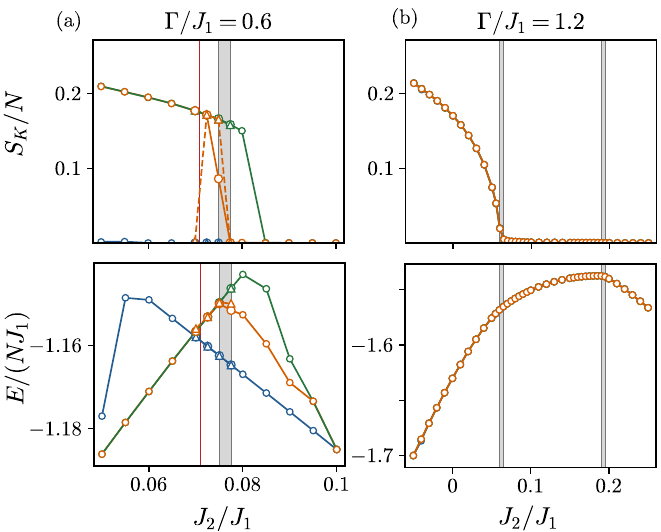}
    \caption{
        (a) Squared clock order parameter,
        $S_K/N=\langle (|K_1|^2+|K_2|^2)/2\rangle$,
        and (b) energy per site, $E/(NJ_1)$, as functions of $J_2/J_1$
        at $T/J_1=0.025$ for $L=48$, with their error bars being smaller
        than the size of the symbols.
        $K_1$ and $K_2$ are the spin Fourier amplitudes at the
        clock ordering wavevectors,
        Orange (random), green (clock), and blue (stripe) symbols are the data from
        different initial states.
        In the dense scan at $\Gamma/J_1=0.6$, circles and triangles
        distinguish runs with different random seeds.
        The phase boundaries lie within the shaded range. 
        The red vertical lines in the top row show the lower bounds of the
        phase boundary obtained from the XXZ chain for the effective dimer model.
    }
    \label{fig:Energyplot}
\end{figure}

\par
We first briefly summarize the previously established results for this model.
When $J_2=\Gamma=0$, the model reduces to the classical antiferromagnetic Ising model on the triangular lattice.
Wannier's exact solution established the absence of a finite-temperature phase transition\cite{Wannier1950TriangularIsing}.
The ground state exhibits macroscopic degeneracy and a finite residual entropy,
while the spin correlation function decays algebraically with distance, indicating critical quasi-long-range order\cite{Stephenson1964TriangularCorrelations,Stephenson1970TriangularAntiferromagnet}.

\par
This accidental degeneracy is lifted by quantum fluctuations induced by the transverse field $\Gamma$\cite{Moessner2000FrustratedIsing} through the mechanism known as order by disorder.
The $\Gamma$-$T$ phase diagram obtained by Isakov and Moessner\cite{Isakov2003Interplay}
using QMC method revealed the emergence of a three-sublattice clock-ordered phase over a finite range of transverse fields, $0< \Gamma/J_1 \lesssim 1.65$\cite{Isakov2003Interplay}. 
This phase extends to finite temperatures in a dome-shaped region and undergoes a transition
to a BKT phase
before eventually entering the paramagnetic phase at higher temperatures\cite{Isakov2003Interplay}.
The transition temperatures near the $\Gamma\to 0$ limit are found to scale approximately
linearly with $\Gamma$\cite{Korshunov2012FiniteTemperature}.

\par
In the classical $J_1$--$J_2$ Ising model at $\Gamma=0$, Monte Carlo simulations have revealed
a first-order transition between the stripe-ordered and paramagnetic phases\cite{Rastelli2005TriangularIsing}.
At $J_2/J_1=1$, this transition was found to be weakly first order\cite{Malakis2007FirstOrder}.
A domain-wall description of stripe melting has also been developed\cite{Korshunov2005StripeDisordering}.
Furthermore, when interactions beyond the next-nearest neighbors are included,
the direct transition can split into two separate transitions with an intermediate nematic phase\cite{Smerald2016Topological}.

\par
Similarly the introduction of $J_2$ into the $J_1$--$\Gamma$
model introduces the stripe phase, bringing additional competition
with the three-sublattice clock order\cite{Zhou2023QuantumTricriticality}.
Ennis {\it et al.} estimated the model parameter for TmZn$_2$GaO$_5$ and placed the material near
the boundary between the quantum paramagnetic and three-sublattice ordered phases 
based on the spin-wave theory and mean-field analysis\cite{Ennis2026TmZn2GaO5}. 
However, the competition among the underlying manifold of
nearly degenerate states is likely underestimated at the
mean-field level, and requires a more precise and quantitative
investigation including both the quantum fluctuations and correlation effects.
\par
In the following subsections, we first present the QMC phase diagram in Fig.~\ref{fig:phase1}, 
and also perform additional mean-field calculations at finite temperature, 
whose substantial difference highlights the role of correlation, particularly
under the interplay of quantum and thermal fluctuation effects represented by $\Gamma$ and $T$.
We further support our results by deriving the exact analytical bound of the stripe phase,
which helps to elucidate the nature of the phase transitions.

\par
We determine the finite-temperature phase boundaries using a
continuous-imaginary-time world-line QMC
\cite{SuzukiMiyashitaKuroda1977QMC,BeardWiese1996ContinuousTime,
ProkofevSvistunovTupitsyn1998ContinuousWorldline,
KawashimaHarada2004WorldLineReview}.
The continuous-time algorithms for the transverse-field Ising models
are detailed in Refs.~[\onlinecite{RiegerKawashima1999ContinuousTime}] and [\onlinecite{Isakov2003Interplay}], 
where we use the local segment-update\cite{Hotta2023QuantumCriticalDynamics}. 
We apply the $L\times L$ lattice with periodic boundary conditions: 
$L=48$ to obtain the low-temperature phase diagram, 
and $L=24,36,48,72,96,120$ for BKT finite-size scaling. 
Simulations start from random, clock, and stripe configurations.
$L=48$ runs use $2\times10^5\,$--$\,3\times10^5$ MCS
for thermalization, followed by $5\times10^5$ MCS for measurement, 
where a single MCS consists of an update over the whole system. 
The physical quantities are evaluated by averaging over 
typically 100 rots per run, with their statistical errors being mostly smaller than the symbols of the figures. 
\par
For the characterization of each phase, we measure the structure factor $S(\bm q)$ 
and define the order parameter, $m_{clock}$ and $m_{\rm stripe}$, as follows: 
\begin{align}
S(\bm q)
&=\frac{1}{L^2}\sum_{i,j}\langle\sigma_i^z\sigma_j^z\rangle
e^{-i\bm q\cdot(\bm r_i-\bm r_j)},\\
m_{\mathrm{clock}}^2
&=\frac{S(\bm Q_{K,1})+S(\bm Q_{K,2})}{2L^2},\\
m_{\mathrm{stripe}}^2
&=\frac{1}{3L^2}\sum_{\mu=1}^{3}S(\bm Q_{M,\mu}),
\end{align}
where $\bm Q_{K,a}$ and $\bm Q_{M,\mu}$ are the clock
and stripe ordering wavevectors, respectively. 
For the determination of the BKT phase, 
we obtain the critical exponent $\eta$ by fitting $m_{\mathrm{clock}}^2\propto L^{-\eta}$.

\begin{figure}[t]
    \centering
    \includegraphics[width=\columnwidth]{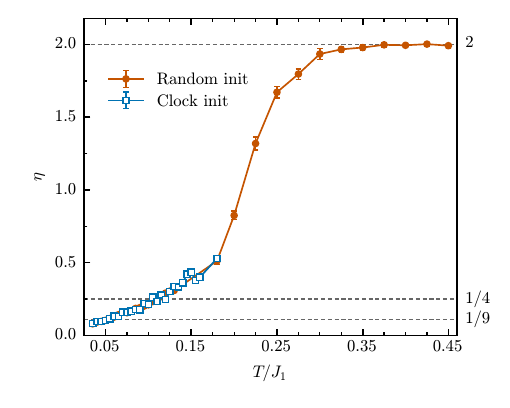}
    \caption{
        Critical exponent $\eta$ as a function of temperature at
        $\Gamma/J_1=0.6$ and $J_2/J_1=0.065$.
        Orange circles and blue squares show results from random and clock
        initial states, respectively.
        At each temperature, $\eta$ is obtained from the negative slope of
        a linear fit of $\log m_{\mathrm{clock}}^2$ versus $\log L$ for
        $L=24,36,48,72,96,120$.
        When two runs with different seeds are available, their estimates
        of $m_{\mathrm{clock}}^2$ are averaged at each size before fitting.
        Error bars show one standard error propagated from the uncertainties
        in $m_{\mathrm{clock}}^2$.
        The dashed lines mark $\eta=1/9$, $1/4$, and $2$.
        The solid lines connect the data points as guides to the eye.
    }
    \label{fig:eta_j2_0065}
\end{figure}

\begin{figure}[tp]
    \centering
    \includegraphics[width=0.9\columnwidth]{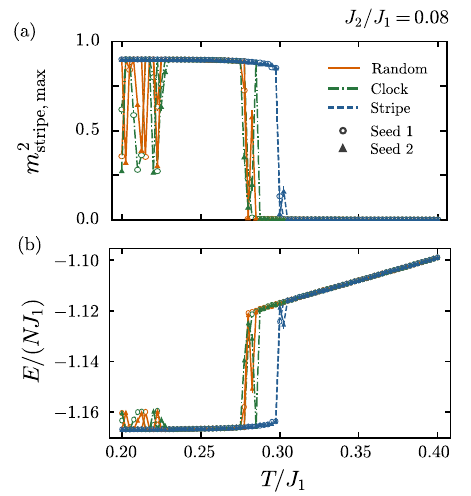}
    \caption{
        (a) Squared stripe order parameter, picking up the maximum value over the three stripe
        directions, $m_{\mathrm{stripe,max}}^2$, 
        and (b) energy per site, $E/(NJ_1)$
        as functions of $T/J_1$ at fixed $J_2/J_1=0.08$ and $\Gamma/J_1=0.6$ for $L=48$,
        with their error bars being smaller than the size of the symbols.
        $M_\mu$ ($\mu=1,2,3$) is the spin Fourier amplitude in two different stripe directions.
        Orange (random), green (clock), and blue (stripe) symbols are the data from
        different initial states,
        where open circles and filled triangles show the two independent runs (not averaged over runs).
    }
    \label{fig:stripeOP}
\end{figure}

\begin{figure*}[tbp]
    \centering
    \includegraphics[width=0.95\textwidth,height=0.52\textheight,keepaspectratio]{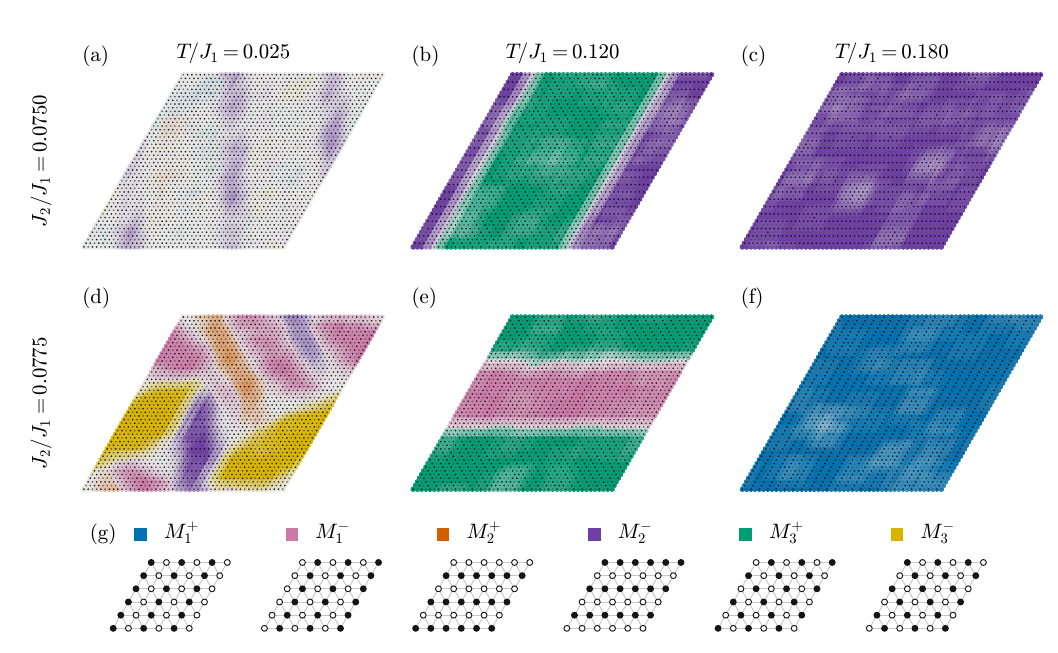}
    \caption{
        Local stripe order in $\tau=0$ spin configurations at
        $\Gamma/J_1=0.6$ and $L=48$.
        Each panel shows one configuration taken at the end of a run
        from a random initial state.
        At each site, we average the spin multiplied by each of the
        three stripe patterns over a centered $7\times7$ window,
        using periodic boundaries.
        The color shows the direction and sign of the component
        with the largest absolute value.
        The two signs distinguish spin-reversed domains of the same
        stripe direction.
        Each color is blended with gray in proportion to the squared
        amplitude of that component: stronger local stripe order
        gives a more saturated color.
    }
    \label{fig:stripe_snapshots}
\end{figure*}

\subsection{Low temperature phase diagram}

We first examine the competition between clock and stripe orders at low temperatures.
Figure~\ref{fig:phase1}(a) shows the phase diagram in the $J_2$--$\Gamma$ plane at a fixed temperature of $T=0.025J_1$ and system size $L=48$.
For small $J_2$, clock order emerges at finite $\Gamma$, and the phase boundary at $J_2=0$ is in quantitative agreement with Ref.~[\onlinecite{Isakov2003Interplay}].
We distinguish clock and stripe order using the structure factors $S_K$ and $S_M$ at their ordering wavevectors 
(See Appendix~\ref{app:low_temperature_boundaries} and Figs.~\ref{fig:Energyplot} and \ref{fig:clockOP} for details.)
\par
In the vicinity of the phase boundary between the clock and stripe phases, the dominant order parameter obtained after relaxation depends sensitively on the choice of initial random state, suggesting the presence of metastable states characteristic of a first-order transition.
For example, at $\Gamma/J_1=0.6$, the system changes from clock to stripe order within the narrow interval $J_2/J_1=0.075$--$0.0775$.
In this interval, simulations initialized in a stripe-ordered state retain a sufficiently large stripe order parameter $m_{\rm stripe}^2$, whereas when starting from either a clock-ordered or a random initial state, $m_{\rm stripe}^2$ is substantially suppressed.
Figure~\ref{fig:Energyplot} compares the energies obtained from these different initial states.
The phase boundary marked with shades locates at a slightly larger $J_2/J_1$ than the energy-crossing point. 
This indicates a finite entropic advantage of the clock-ordered or disordered states over the stripe-ordered state, even at this relatively low temperature. 
\par
The mean-field phase boundaries are shown by broken lines, which we obtained in the manner shown in Appendix A. 
One finds approximately a factor of 1.5 difference in their location about $\Gamma/J_1$ than the QMC ones, 
significantly overestimating the stability of the ordered phases.
Otherwise, the profiles are quite consistent with each other.

\subsection{BKT region at $\Gamma/J_1=0.6$}

The BKT phase exhibits quasi-long-range spin order, with spin correlations decaying algebraically with distance.
Accordingly, the squared clock order parameter scales as $m_{\mathrm{clock}}^2 \propto L^{-\eta}$.
Upon approaching the BKT phase from the high-temperature side,
the upper boundary is identified by the exponent $\eta=1/4$, while the lower boundary,
separating the BKT and clock-ordered phases, is characterized by $\eta=1/9$.

Figure~\ref{fig:eta_j2_0065} shows the temperature dependence of $\eta$ at $J_2/J_1=0.065$.
We plot two sets of data points with filled and open symbols, obtained from simulations initialized with random and clock-ordered states, respectively.
The two sets show good quantitative agreement, indicating that the estimated exponent is largely independent of the initial conditions.

The finite-temperature phase diagram in Fig.~\ref{fig:phase1}(b) summarizes the phase boundaries obtained from our scaling analysis as functions of $J_2/J_1$.
These boundaries also show only a weak dependence on the choice of initial states.
Both the clock and BKT phases shrink approximately linearly with increasing $J_2/J_1$,
while the BKT phase retains a finite temperature range as the stripe phase emerges.
In this regime, however, determining the phase boundaries becomes increasingly difficult, as discussed in the next subsection.

\subsection{Stripe order and domain formation}

Figure~\ref{fig:stripeOP} shows the temperature dependence
of the stripe order parameter and energy density at
$J_2/J_1=0.08$, which lies within the region where the clock
and stripe phases compete.
Unlike the other plots, we show the results of two independent
runs (Seed 1 and 2) without averaging.
We observe hysteresis around $T/J_1\sim 0.28$--$0.30$,
manifested as a significant difference in the temperatures
at which discontinuous changes occur depending on whether
the simulations are initialized from stripe-ordered or random states.

Similar discontinuities also appear at $T\lesssim 0.023$,
where strong competition between the clock or BKT phases
and stripe order is expected.
We therefore use the results obtained from random initial
states to determine the phase boundary in
Fig.~\ref{fig:phase1}(b), while explicitly indicating
the temperature range over which metastable states are observed.

\par
Figure~\ref{fig:stripe_snapshots} shows representative snapshots
taken during the Monte Carlo simulations at different temperatures
and at $J_2/J_1=0.075$ and $0.0775$,
which lie within the region of the first-order transition.
At $T/J_1=0.12$, we observe two stripe domains
with different ordering directions,
which break into smaller domains at lower temperatures. 
Such domain formation suppresses the amplitude
of the global stripe order parameter.
Once formed, the domains must overcome an energy barrier
to merge into a single stripe-ordered domain.
As this barrier becomes increasingly difficult to overcome
at lower temperatures, the domains remain fragmented
in simulations initialized from random states.
At $T/J_1=0.18$, by contrast, such domain structures
are no longer observed, and stripe order becomes stable.
The energy of these states as a function of temperature
indeed exhibits stepwise changes
(see Fig.~\ref{fig:G0p6_energy_vs_T}),
consistent with the observed stripe-domain structures.

\section{Quantum dimer model}
\label{sec:dimer_model}
\begin{figure*}[tb]
    \centering
    \includegraphics[draft=false,width=\textwidth]{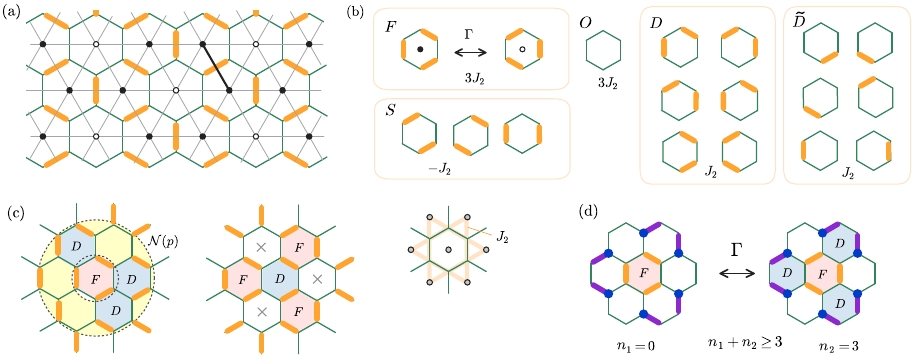}
    \caption{%
        Quantum dimer model on a honeycomb lattice with an extra potential term. 
        (a) UUD/DDU spin configuration on the triangular lattice 
        and the corresponding dimer covering patterns on the dual honeycomb lattice. 
        Filled and open circles represent $\sigma_i^z=1$ and $-1$, respectively, 
        and the bold bonds are dimers. 
        (b) Five different classes of configurations of dimers on a hexagonal plaquette 
         that appear in the dimer coverings, which are different in energy by about $J_2$ 
         ($F,O,D,\tilde{D}, S$). 
         Flippable hexagons ($F$) have staggered dimer patterns and mix via $\Gamma$. 
        (c) $p$-th hexagon and its surroundings $\mathcal{N}_p$ (left panel). 
         The right panel is an example showing that the $D$ hexagon has at most three surrounding $F$. 
        (d) Cluster unit consisting of seven hexagons, with center $F$ and the surroundings. 
         Each blue bullet site hosts one dimer, 
         and thus the surrounding hexagons have either zero, one, or two purple dimers, 
         and those with one and two purple dimers become $D$ in either of the two $F$ configurations. 
    }
    \label{fig:dimer_processes}
\end{figure*}
Having clarified the overall competition between clock and stripe orders numerically, 
we now illustrate the underlying energetics analytically 
by mapping the spin model to the quantum dimer model.

\subsection{Effective quantum dimer Hamiltonian}
We consider the strong-coupling region, $J_1\gg J_2,\Gamma$ of Eq.(\ref{eq:hamiltonian}),
and divide it into $\mathcal{H}=\mathcal{H}_1+\mathcal{V}$, where
$\mathcal{H}_1$ is the $J_1$ term, and $\mathcal{V}$ consists of $J_2$ and $\Gamma$ terms,
the latter being treated as a perturbation.
The ground states of the triangular Ising model, $\mathcal{H}_1$, has each elementary triangle containing
exactly one frustrated nearest-neighbor bond.
More than half of the Hilbert space belongs to these configurations, 
referred to as up-up-down (UUD) or down-down-up (DDU) configurations\cite{Wannier1950TriangularIsing},
which can be mapped onto the dimer model on a dual honeycomb lattice;
when the honeycomb bond crosses the frustrated bond of the triangular lattice,
we place a dimer (bold bond), and the resultant dimer configurations
are called ``dimer coverings"\cite{Moessner2000FrustratedIsing},
as shown in Fig.~\ref{fig:dimer_processes}(a).

\par
Let $\mathcal{P}$ be the projector onto the ground-state manifold of $\mathcal{H}_1$, represented by dimer coverings. 
At the leading order in $\mathcal{V}$, the effective Hamiltonian is given as
\begin{equation}
\mathcal{H}_{\mathrm{eff}}
=\mathcal{P}(\mathcal{H}_1+\mathcal{V})\mathcal{P}
+\mathcal{O}\big(\Gamma^2/J_1\big).
\label{eq:projected_dimer_hamiltonian}
\end{equation}
In the projected subspace, the hexagonal plaquette can thus host up to three dimers, 
since each honeycomb site belongs to exactly one dimer. 
There are two configurations with three dimers, aligned alternatively, 
shown in Fig.~\ref{fig:dimer_processes}(b), which we are called ``flippable hexagons", 
as they exchange when the center spin flips due to $\Gamma$. 
The hexagons with two dimers obtained by depleting one of the dimers from the flippable hexagons 
are shown in Fig.~\ref{fig:dimer_processes}(c), which we label as ``$D$". 
We also have a one-dimer hexagon as a  counterpart, depleting two hexagons instead of one, 
which call ``$\tilde{D}$''. 
The three different configurations with two dimers placed face to face are the source of the 
staggered dimer phase, labeled ``$S$'', 
and the remaining one is the zero-dimer hexagon, ``$O$". 
All these configurations have the same energy in terms of $J_1$, however, 
the introduction of $J_2$ modifies their energy in a way that the 
next-nearest pair occupation of dimers or vacancies of bonds raises the energy. 
Therefore $F$ hexagon and the zero-dimer hexagon both have energy $3J_2$, 
and $D$ hexagon and one-dimer $\tilde D$ have energy $J_2$. 
\par
Let us set the total number of hexagons as $N$. 
The diagonal energy evaluated by $\mathcal{H}_{\rm eff}$ then becomes, 
\begin{equation}
(\mathcal{H}_{\rm eff})_{\rm diag}= -NJ_1
 +J_2(3N_O+N_{\tilde D}+ N_D-N_S+3N_F), 
\end{equation}
where $N_X$ ($X=O,\tilde D, D,S,F$) are numbers of hexagons belonging to the above-mentioned groups. 
Here, however, the dimers are shared by the neighboring hexagons, which gives two constraints; 
\begin{align}
&N_F=2N_0+ N_{\tilde D}, \notag \\
&N= N_0+N_{\tilde D}+N_D+N_S+N_F. 
\label{eq:constraint}
\end{align}
The first constraint comes from the fact that there are two dimers per hexagon on average, 
meaning that the odd-dimer hexagons need to satisfy $2N=  N_{\tilde D} + 2N_D+2N_S+3N_F$. 
By eliminating $N_{\tilde D}$, and accordingly $N_{\tilde S}$, and $N_{\tilde O}$ using Eq.(\ref{eq:constraint}), the the energy reduces to 
\begin{equation}
(\mathcal{H}_{\rm eff})_{\rm diag}=- N(J_1+J_2)+6J_2 N_F+2J_2N_D. 
\end{equation}
In the following, we discard the first two terms about $N$, which are constants. 
Then, Eq.(\ref{eq:projected_dimer_hamiltonian}) is rewritten in terms of hexagonal plaquette degrees 
of freedom as 
\begin{align}
\mathcal{H}_{\mathrm{eff}} &= 
\sum_{p} (-\Gamma \hat T_p +   6J_2\hat F_p + 2J_2 \hat D_p  ),
\notag \\
&\hat T_p = \big|\hexolsm_p\big\rangle\big\langle\hexorsm_p\big|\!+\text{h.c.} ,
\notag\\
&\hat F_p
= \big|\hexolsm_p\big\rangle\big\langle\hexolsm_p\big|+ \big|\hexorsm_p\big\rangle\big\langle\hexorsm_p\big|, 
\notag\\
&\hat D_p
= \big|\hexlack_p\big\rangle\big\langle\hexlack_p\big| + (\textrm{C$_6$ rotations}), 
\label{eq:effham}
\end{align}
where $\hat F_p$ and $\hat D_p$ terms count the the potential energies of the $p$-th hexagon
when detecting the $F$ and $D$ hexagons, respectively. 
$N_F$ and $N_D$ are the sum of $\hat F_p$ and $\hat D_p$ terms over the system, respectively. 
In this representation, clock and stripe order correspond to
plaquette and staggered dimer order, respectively. 
\par

%
\subsection{Instability of staggered dimer order}
\subsubsection{Anderson bound}
The effective Hamiltonian provides a rigorous upper bound, $(J_2/\Gamma)_c$, 
above which the staggered dimer order is stable. 
To establish this bound, we employ the Anderson-bound analysis,
which decomposes the Hamiltonian into a sum of local terms
and uses the sum of their respective lowest eigenvalues
as a lower bound on the ground-state energy of the full
Hamiltonian \cite{Anderson1951EnergyBounds}. 
\par
By rewriting Eq.(\ref{eq:effham}) as,
\begin{align}
\mathcal{H}_{\mathrm{eff}}
=&\Gamma \sum_{p}
(\hat F_p-\hat T_p)
+(6J_2-\Gamma)N_F+2J_2N_D,
\label{eq:qdm_simple_positive_decomposition}
\end{align}
we obtain a decomposition into positive semidefinite terms
for $J_2/\Gamma\geq1/6$.
This yields a simple sufficient condition for the stability
of the staggered dimer order.
In a staggered dimer state, $N_F=N_D=0$,
and consequently $\hat T_p$ is inactive.
The ground-state energy therefore attains the lower bound of zero. 
Resultantly, the staggered dimer state is a ground state 
for $J_2/\Gamma\geq1/6$, implying that the critical ratio
satisfies $(J_2/\Gamma)_c\leq1/6$.

\subsubsection{Improvement of the bound}
\label{app:staggered_upper_bound}
The Anderson bound is improved by considering a larger cluster unit. 
Here, unlike the conventional analysis that straightforwardly evaluates the energy of the cluster\cite{KranitzPenc2026AndersonBounds}, 
we introduce a fictitious two-level system on the cluster unit by hand, 
and reconstruct the Hamiltonian using that unit, and show its positive semidefiniteness to obtain the bound. 
\par
Let us choose a hexagonal plaquette labeled by $p$ and additional six surrounding plaquettes, 
sharing their edges with $p$, which we denote as $\mathcal{N}(p)$, shown in Fig.~\ref{fig:dimer_processes}(c). 
We would like to include the energy of the $D$ hexagon into the evaluation of the bound, 
since the aforementioned d bound only considered the positivity of the second term 
of Eq.(\ref{eq:qdm_simple_positive_decomposition}) that had the energy contribution from the $F$ hexagon. 
Suppose that we have $D$ hexagon at the center (see the right panel of Fig.~\ref{fig:dimer_processes}(c)), 
in which case, at least three of the surrounding hexagons cannot be flippable. 
Therefore, there are maximally three pairs of $D$ and $F$ allowed for each $D$. 
\par
Next, we introduce an operator counting the number of $D$ hexagon among the surrounding $\mathcal{N}(p)$ as, 
\begin{equation}
\hat D_p^{(6)}=\sum_{q\in\mathcal{N}(p)}\hat D_q. 
\end{equation}
Then, one can say that the combination of a flippable hexagon and its surrounding $D$'s would satisfy the 
following inequality, 
\begin{equation}
\sum_p\hat F_p\hat D_p^{(6)}\leq3N_D. 
\label{eq:separated_counting_bound}
\end{equation}
This is because the l.h.s. counts the number of neighboring $F$-$D$ pairs, which is 
maximally $3N_D$ as we have mentioned earlier. 
\par
By making use of the above inequality, we introduce a cluster operator that adds to the center cluster energy 
the $F$-$D$ coupled energy counting,  
\begin{equation}
\hat h_p(\eta)
=-\Gamma\hat T_p+6J_2\hat F_p 
+2\eta\: J_2\hat F_p\hat D_p^{(6)},
\end{equation}
where the ratio of the center and surrounding terms is controlled by the parameter $\eta$. 
Using this cluster operator, our QDM Hamiltonian in Eq.(\ref{eq:effham}) is rewritten as
\begin{align}
\mathcal{H}_{\mathrm{eff}}
&=\sum_p\hat h_p(\eta)+\hat R(\eta),
\label{eq:flower_decomposition}\\
\hat R(\eta)
&=2J_2\Big(
N_D-\eta\sum_p\hat F_p\hat D_p^{(6)}
\Big), 
\end{align}
which contains the residual term $R(\eta)$ to erase the $\eta$ term that we have introduced in $\hat h_p$ by hand. 
Due to the inequality, (\ref{eq:separated_counting_bound}), 
one can show that the residual term is positive semi-definite by setting the parameter 
within the range $0\le \eta\le 1/3$: 
\begin{equation}
\hat R(\eta)
\geq2J_2(1-3\eta)N_D
\geq0. 
\end{equation}
\par
The next step is to evaluate $\hat h_p(\eta)$ within the range of $0\le \eta\le 1/3$ 
for an isolated cluster consisting of seven hexagons. 
As shown in Fig.~\ref{fig:dimer_processes}(d), one needs to consider 
two different $F$ configurations on the center hexagon, and fix the surrounding dimer configurations. 
For the six sites marked with a bullet, the purple dimer is connected in one of the three different bond directions, 
and the number of these purple dimers is either zero, one, or two. 
When the hexagon has one or two purple dimers, it becomes a $D$ hexagon for either of the 
$F$ configurations at the center hexagon. 
Let us count the number of such $D$ hexagons for the two configurations as $n_1$ and $n_2$. 
Then, the representation of $\hat h_p(\eta)$ the two flippable states yield, 
\begin{equation}
h_p(\eta)\big|_F =
\begin{pmatrix}
J_2(6+2\eta n_1)& -\Gamma\\
-\Gamma &J_2(6+2\eta n_2)
\end{pmatrix},
\label{eq:flower_local_block}
\end{equation}
where the subscript $F$ indicates that the matrix is spanned by the flippable center hexagon states 
and its fixed surroundings. 
Here, one can construct zero-purple dimer states up to three on the surrounding hexagon, 
and thus we find $n_1+n_2 \ge 3$. 
Using this relation combined with $n_1n_2\ge 0$, we find, 
\begin{align}
\det\hat h_p(\eta)\big|_{F}
={}&J_2^2\left[
36+12\eta(n_1+n_2)+4\eta^2n_1n_2
\right]-\Gamma^2
\nonumber\\
\geq{}&36(1+\eta)J_2^2-\Gamma^2.
\end{align}
Since the diagonal entries are nonnegative,
the matrix has nonnegative eigenvalues when
\[
\frac{J_2}{\Gamma}
\geq\frac{1}{6\sqrt{1+\eta}}.
\]
The lowest threshold within $0\leq\eta\leq1/3$
is reached at $\eta=1/3$, giving
\[
\frac{J_2}{\Gamma}
\geq\frac{1}{4\sqrt3}
\simeq0.144338.
\]
Under this condition, we find $\hat h_p(\eta)\geq0$ for every $p$ and $\hat R(\eta)\geq0$, 
which gives $\mathcal{H}_{\mathrm{eff}}\geq0$. 
Accordingly, the staggered dimer state has zero energy
and is therefore a ground state. 
The phase transition should thus occur within $(J_2/\Gamma)_c \le (4\sqrt{3})^{-1}$, 
giving the upper bound. 
To be strict, this upper bound applies to Eq.(\ref{eq:effham}) at zero temperature, 
and not strictly for the original Hamiltonian. 
However, as we show in Fig.~\ref{fig:phase1}(b) in red solid line, this bound shows
excellent agreement with the actual first-order transition line of 
the original Hamiltonian determined by QMC. 

\subsection{Loop excitation from the staggered dimer order}
\label{app:finite_temperature_data}

\subsubsection{Exact energy of a single winding-loop excitation}
\label{sec:single_winding_loop}
\begin{figure}[t]
    \centering
    \includegraphics[width=\columnwidth]{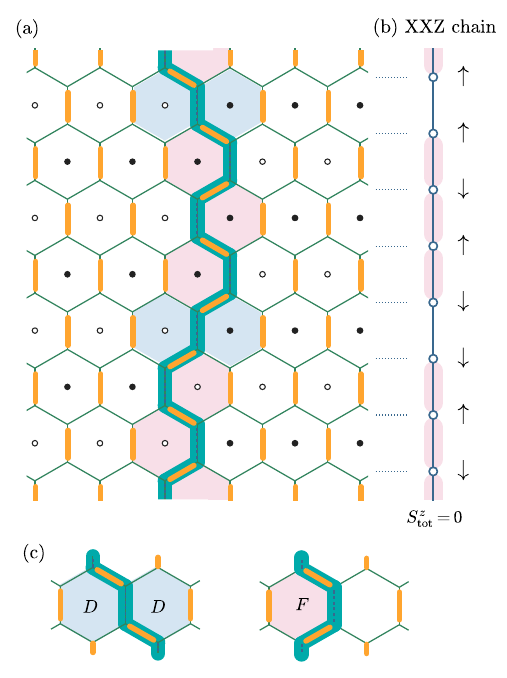}
    \caption{
        Schematic illustration of the loop excitation
        from a staggered dimer order.
        (a) Staggered dimer covering is partially destroyed
        along a path shown in bold line. 
        The corresponding $\sigma_i^z=\pm1$
        spin configurations of the original triangular
        transverse Ising model are shown in filled and open circles at the center of the hexagon.
        The dimers align in a staggered manner along the loop,
        and exchanging the dimer and non-dimer bonds along the loop
        recovers the staggered dimer configuration. 
        (b) Mapping of the excited loop to the spin-1/2 XXZ chain,
        where we assign the two different dimer directions
        to the up and down spins, $S_i^z=\pm1/2$. 
        (c) For the loop crossing the two adjacent $D$ hexagons, 
        the dimers have the same orientation, and 
        the corresponding effective spins align parallelly. 
        For the spins between the $F$ and $O$ hexagons, 
        the two dimers align in different directions, and the spins are antiparallel. 
    }
    \label{fig:xxz_winding_loop}
\end{figure}

The elementary excitation from the staggered dimer order is described by
a single loop that winds over the periodic boundary along the stripe, 
where the dimers are aligned alternatively. 
We first calculate the exact excitation energy of the loop of length $2M$ in a unit of bond, 
where the dimers on that loop are mapped onto a periodic spin-$1/2$ chain of system size $M$,
as shown in Fig.~\ref{fig:xxz_winding_loop}. 
We assign the two dimer orientations to the up and down spin orientations, $S_i^z=\pm1/2$, 
and since the number of dimers in different orientations are the same 
for the closed loop, the corresponding spin chain preserves the total-$S_z$ number. 

The effective Hamiltonian that describes this loop excitation consists of fluctuation and potential energy terms.
When the transverse field term is applied to the flippable hexagons that share three successive edges with the loop,
it modifies the path of the loop to the one along the neighboring column of the corresponding hexagon,
which, in the language of effective spin chains, exchanges the two adjacent spin orientations,
$(S_i^+S_{i+1}^-+S_i^-S_{i+1}^+)$. 

Figures~\ref{fig:xxz_winding_loop}(a) and \ref{fig:xxz_winding_loop}(b) show 
an example of the dimer configuration along the loop and the corresponding spin configuration. 
The flippable hexagon corresponds to having an antiparallel spin pair on the spin chain, 
and thus by setting the number of flippable hexagons on the loop to $n_F$, 
we find $n_F$ antiparallel pairs and $M-n_F$ parallel-spin pairs, that yields, 
\begin{equation}
n_F =\frac{M}{2}-2\sum_{i=1}^{M}S_i^zS_{i+1}^z. 
\end{equation}
The Ising excitation energy evaluated for this loop against the dimer covering state is, 
$\Delta \langle {\cal H}_2\rangle= 4J_2(M-n_F)+6J_2n_F$, 
and by adding it to the exchange term, 
we obtain a spin-1/2 XXZ Hamiltonian, 
\begin{align}
\mathcal{H}_{\mathrm{loop}}
={}&5J_2M
-2\sum_{i=1}^{M}
\Big[
\Gamma(S_i^xS_{i+1}^x+S_i^yS_{i+1}^y)
\notag\\
&\hspace{35mm}
+2J_2S_i^zS_{i+1}^z
\Big].
\label{eq:single_loop_hamiltonian}
\end{align}
From the Bethe ansatz solution,
the lowest excitation energy per unit length is
evaluated for $M\rightarrow\infty$
\cite{Bethe1931,YangYang1966XXZ}. 
To our purpose, it is natural to consider the parameter range
in the Tomonaga-Luttinger liquid state
where $|2J_2/\Gamma|<1$. 
For the exchange anisotropy of $\theta=\arccos(-2J_2/\Gamma)$,
the excitation energy per bond reads, 
\begin{align}
\Delta\varepsilon
&=5J_2
+2\Gamma\left[
\frac{\cos\theta}{4}
-\frac{\sin\theta}{2}I(\theta)
\right]
\notag\\
&=4J_2-\Gamma\sin\theta I(\theta), 
\notag\\
&I(\theta) = \int_{-\infty}^{\infty} \frac{\sinh\left[(\pi-\theta)x\right] }{
\sinh(\pi x)\cosh(\theta x)}\,dx.
\end{align}
The instability against this loop excitation takes place at 
$\Delta \varepsilon = 0$, which means that the stripe phase is stable at 
\begin{equation}
\frac{J_2}{\Gamma }
\gtrsim 0.1183. 
\end{equation}
Accordingly, $(J_2/\Gamma)_c\ge 0.1183$ is the lower bound of the phase transition point. 
This bound is shown in the solid red line
in Fig.~\ref{fig:phase1}(a). 
Although this instability is not the first order against the clock phase, 
the bound itself shows very good agreement with the numerical first-order phase boundary.

\begin{figure}[t]
    \centering
    \includegraphics[width=\columnwidth]{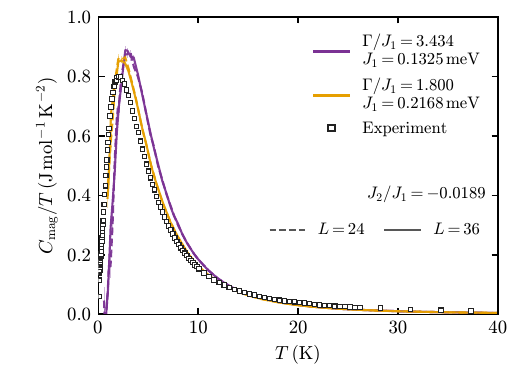}
    \caption{
        Zero-field magnetic specific heat divided by temperature,
        $C_{\mathrm{mag}}/T$, for TmZn$_2$GaO$_5$.
        Open squares are experimental points \footnote{By the courtecy of Sara Haravifard.}
        [Fig.~2(b) of Ref.~[\onlinecite{Ennis2026TmZn2GaO5}].
        Purple curves show QMC results with the reported parameters
        used in the mean-field calculation in Ref,[\onlinecite{Ennis2026TmZn2GaO5}].
        Orange curves show QMC results with $\Gamma/J_1=1.8$.
        Both sets use $J_2/J_1\simeq-0.0189$.
        Dashed and solid lines show $L=24$ and $L=36$, respectively.
        Each curve is the average of two independent simulation batches
        at the same size.
For comparison, we used $\Gamma/J_1=1.8$ at the same $J_2/J_1$
and fitted only the overall energy scale over $1.2$--$50\,\mathrm{K}$.
    }
    \label{fig:tmzn_heat_capacity}
\end{figure}

\section{Summary and Discussion }
We have clarified the finite-temperature phase diagram of the triangular-lattice $J_1$--$J_2$ transverse-field Ising model using QMC simulations.
A finite transverse field $\Gamma$ stabilizes clock order and a BKT phase at low temperatures for $\Gamma/J_1\lesssim 1.8$,
through the interplay of geometrical frustration and quantum fluctuations.
The introduction of a finite antiferromagnetic next-nearest-neighbor interaction $J_2>0$
disfavors the clock-type spin configurations, in which the next-nearest-neighbor spins on a hexagon are ferromagnetically aligned, and thus suppresses clock order.
Consequently, we find that stripe order replaces clock order, with a first-order transition plane extending up to a finite temperature of $T/J_1\lesssim 0.1$.
Remarkably, this first-order transition plane includes boundaries between the BKT and stripe phases as well as between the clock and stripe phases.
These transitions are difficult to locate solely from numerical simulations because the results depend strongly on the initial conditions of the QMC runs. In particular, we observe distinct stripe domains as metastable states, which fragment into smaller domains at lower temperatures.
\par
We derived a quantum dimer model as a low-energy effective description in the regime $J_1\gg \Gamma, J_2$.
The $J_2$ interaction introduces additional potential terms into the conventional dimer model, which accounts only for the energetics of flippable hexagons.
Using the Anderson-bound analysis and evaluating the loop excitation energy, we estimated the stability limit of the staggered dimer order, which corresponds to stripe order in the original spin model. The resulting bound on the stability of stripe order agrees remarkably well with the first-order phase boundary obtained from QMC, supporting the quantitative reliability of our numerical results.
\par
Based on these findings, we now discuss two related issues: comparison with experimental results and the implications of our effective model for the spin-liquid phase in the quantum dimer model.
\par
As an experimental realization of the transverse-field $J_1$--$J_2$ Ising model, we focus on TmZn$_2$GaO$_5$.
A previous analysis combining spin-wave theory with neutron-scattering data estimated the model parameters to be $J_2/J_1\simeq-0.0189$ and $\Gamma/J_1\simeq3.43$\cite{Ennis2026TmZn2GaO5}, using the notation of Eq.~(\ref{eq:hamiltonian}).
In the mean-field phase diagram adopted in that study, these parameters place the material close to the boundary between the three-sublattice ordered phase (noting that mean-field theory does not capture the true clock order)
and the quantum paramagnetic phase.
However, our results reveal substantial differences between the phase boundaries obtained by QMC and mean-field theory, reflecting the importance of correlation and fluctuation effects beyond the mean-field approximation.
Accordingly, using our QMC phase diagram, the material is located well inside the paramagnetic phase, far from the phase boundary, as indicated by the circle in Fig.~\ref{fig:phase1}(a).
\par
To obtain a more accurate estimate of the model parameters,
we directly compare the experimental specific-heat data with our QMC results.
Figure~\ref{fig:tmzn_heat_capacity} shows the results for two parameter sets: $\Gamma/J_1=1.8$ with $J_1=0.2168\,$meV and $\Gamma/J_1=3.434$ with $J_1=0.1325\,$meV.
For the same value of $J_2/J_1\simeq -0.0189$, we find that the results for $\Gamma/J_1=1.8$ are in much better agreement with the experimental data.
Importantly, with this revised parameter estimate, the material is located close to the boundary between the clock-ordered and paramagnetic phases in our QMC phase diagram.
Further improvements in the agreement may be possible by varying $J_2/J_1$, and we expect the material to lie in the vicinity of the phase transition.
Since the temperature dependence of the specific heat is generally very sensitive to the types of model and parameters\cite{Hotta2026}, 
this agreement supports the original proposal that TmZn$_2$GaO$_5$ is well described by the transverse-field $J_1$--$J_2$ Ising model.
\par
Finally, we briefly discuss the relation between our low-energy effective model,
Eq.~(\ref{eq:projected_dimer_hamiltonian}), and previously studied quantum dimer models.
The conventional QDM is described by ${\cal H}_{\rm QDM}= \sum_p (-t \hat T_p + v \hat F_p)$
and does not contain the $\hat D_p$ term introduced by $J_2$.
The ground-state phase diagram of the QDM on the honeycomb lattice consists of three phases:
columnar order for $v/t<-0.2$, plaquette order for $-0.2<v/t<1$, and staggered order for $v/t>1$.
In contrast, the transverse-field Ising model without $J_2$ maps onto the QDM with $t=1$ and $v=0$, realizing plaquette order, which corresponds to clock order in the original spin model.
At the Rokhsar--Kivelson (RK) point, $t=v$, the exact ground state is an equal-weight superposition of all dimer coverings, providing a canonical realization of a quantum spin liquid.
In our model, the additional $J_2$ interaction generates the $\hat D_p$ term and drives the system toward staggered dimer order. Accordingly, we find no spin-liquid phase between the clock-ordered and stripe-ordered phases.
Indeed, such additional interactions can substantially modify the phase structure in the vicinity of the RK point\cite{RokhsarKivelson1988,Schlittler2015ExtendedQDM}.
When a third-neighbor interaction $J_3$ is included, and the parameters are chosen as $J_2=2J_3$, the $\hat D_p$ term vanishes\cite{Zhou2021EmergentRK}. However, an emergent potential term acting on dimer-free plaquettes still prevents the system from reaching the RK point. To date, no spin model that naturally maps onto the RK point has been reported,
and finding such a realization remains an interesting future perspective.

\begin{acknowledgments}
We thank Sara Haravifard for experimental input. 
The numerical calculations were performed using the facilities of the Supercomputer Center,
the Institute for Solid State Physics, the University of Tokyo.
S.O.\ acknowledges support from the WINGS-QSTEP Program at the University of Tokyo.
The work was supported by JSPS KAKENHI Grants No. JP26K00627 and JP26H00635 from the Ministry of Education, Science, Sports and Culture
of Japan. 
\end{acknowledgments}

\appendix
\section{Mean-field theory for finite temperature}
\label{sec:mf}
The mean-field theory distinguishes three different phases, 
the clock-ordered, stripe-ordered, and paramagnetic phases, 
each with different spatial configurations of order parameters. 
The mean-field Hamiltonian is given as 
\begin{equation}
\mathcal{H}_0
=
-\sum_{i=1}^{N}
\left(
\lambda_i\sigma_i^z+\Gamma\sigma_i^x
\right),
\label{eq:trial_hamiltonian}
\end{equation}
which includes the order parameter, 
$\lambda_i$, which are assumed to have maximally three fold periodicity, 
and are determined self-consistently. 
The operators $\mathcal{O}$ are evaluated as, 
$\langle\mathcal{O}\rangle_0= \operatorname{Tr} \mathcal{O}e^{-\beta\mathcal{H}_0} 
/ \operatorname{Tr}e^{-\beta\mathcal{H}_0}$. 
Accordingly, the Gibbs--Bogoliubov inequality gives
\begin{equation}
F_{\mathrm{var}}\bigl[\{\lambda_i\}\bigr]
= F_0+
\left\langle
\mathcal{H}-\mathcal{H}_0
\right\rangle_0,
\qquad
F\leq F_{\mathrm{var}}\bigl[\{\lambda_i\}\bigr].
\label{eq:gibbs_bogoliubov}
\end{equation}
with $F_0=-\beta^{-1}\ln \big({Tr}e^{-\beta\mathcal{H}_0}\big)$, 
Here, for convenience, we introduce 
\begin{equation}
\varepsilon(\lambda)= \sqrt{\lambda^2+\Gamma^2},
\qquad
m(\lambda)=
\frac{\lambda}{\varepsilon(\lambda)}
\tanh\left[\beta\varepsilon(\lambda)\right].
\label{eq:single_site_magnetization}
\end{equation}
Then, the local magnetization is given as 
\begin{equation}
m_i=
\langle\sigma_i^z\rangle_0=m(\lambda_i), 
\label{eq:local_magnetization}
\end{equation}
and we obtain the variational free energy as 
\begin{align}
F_{\mathrm{var}}\bigl[\{\lambda_i\}\bigr]
={}&-\beta^{-1}
\sum_i\ln\left[
2\cosh\left(
\beta\varepsilon(\lambda_i)
\right)
\right]
\nonumber\\
&+
\frac{1}{2}
\sum_{i,j}
\widetilde{J}_{ij}m_i m_j
+
\sum_i\lambda_i m_i,
\label{eq:variational_free_energy}
\end{align}
where $\widetilde{J}_{ij}=J_1$ ($J_2$) for nearest-neighbor
(next-nearest-neighbor) pairs and is zero otherwise.
\par
For the three-sublattice clock-ordered state, we take 
$(\lambda_A,\lambda_B,\lambda_C) =(\lambda,-\lambda,0)$, 
which yields 
$(m_A,m_B,m_C)= \bigl(m(\lambda),-m(\lambda),0\bigr)$. 
The corresponding free energy per site is, 
\begin{align}
f_{\mathrm{clock}}(\lambda)
={}&
-\left(J_1-2J_2\right)m(\lambda)^2
\nonumber\\
&+
\frac{2}{3}\lambda m(\lambda)
-
\frac{2}{3\beta}
\ln\left[
2\cosh\left(\beta\varepsilon(\lambda)\right)
\right]
\nonumber\\
&-
\frac{1}{3\beta}
\ln\left[
2\cosh\left(\beta\Gamma\right)
\right].
\label{eq:clock_free_energy}
\end{align}
Similarly, the two-sublattice stripe-ordered state 
has $\lambda_1$ and $\lambda_2$, and $m_\alpha=m(\lambda_\alpha)$ for $\alpha=1,2$, 
and 
\begin{align}
f_{\mathrm{stripe}}(\lambda_1,\lambda_2)
={}&
\frac{J_1+J_2}{2}
\left(
m_1^2+4m_1m_2+m_2^2
\right)
\nonumber\\
&+
\frac{1}{2}
\left(
\lambda_1m_1+\lambda_2m_2
\right)
\nonumber\\
&-
\frac{1}{2\beta}
\sum_{\alpha=1}^{2}
\ln\left[
2\cosh\left(
\beta\varepsilon(\lambda_\alpha)
\right)
\right].
\label{eq:stripe_free_energy}
\end{align}
The paramagnetic solution has $\lambda_i=m_i=0$ and the corresponding free energy, 
\begin{equation}
f_{\mathrm{para}}
=
-\frac{1}{\beta}
\ln\left[
2\cosh\left(\beta\Gamma\right)
\right].
\label{eq:paramagnetic_free_energy}
\end{equation}
The phase boundaries shown in Fig.~\ref{fig:phase1} are obtained by the 
straightforward comparison between the three free energies.

\section{Order parameters and low-temperature phase boundaries}
\label{app:low_temperature_boundaries}

\begin{figure}[tp]
    \centering
    \includegraphics[width=\columnwidth]{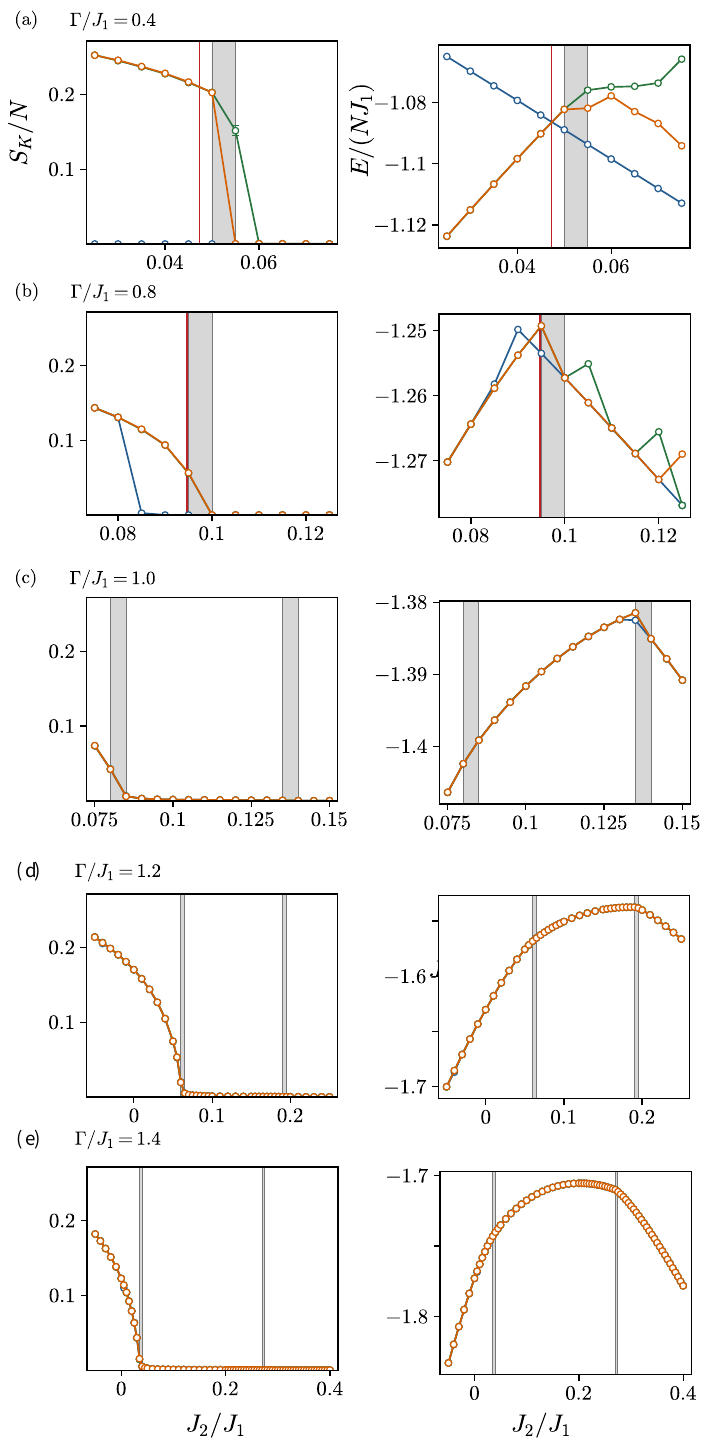}
    \caption{
        Squared clock order parameter,
        $S_K/N=\langle (|K_1|^2+|K_2|^2)/2\rangle$, and energy density $E/(NJ_1)$
        as functions of $J_2/J_1$ at $T/J_1=0.025$ for $L=48$,
        at (a)-(e) $\Gamma/J_1=0.4, 0.8, 1.0, 1.2, 1.4$.
        $K_1$ and $K_2$ are the structure factors of clock-ordering wave vectors.
       Orange, green, and blue symbols show results from random,
clock, and stripe initial states, respectively. Each point is an
average from one run. Error bars are estimated from the lot averages
(100 lots per run) and are smaller than the symbols.
    }
    \label{fig:clockOP}
\end{figure}

Figure~\ref{fig:clockOP} shows the order parameters of the clock order, 
$S_K/N=\langle (|K_1|^2+|K_2|^2)/2\rangle$, and energy density $E/(NJ_1)$,
which we applied to determine the phase diagram of Fig.~\ref{fig:phase1}. 
The shaded range of $J_2/J_1$ indicates the location of the phase transition. 
We plot the data obtained from the clock and stripe initial states separately 
to see how the initial order persists as metastable states. 
\par
\begin{figure}[tp]
    \centering
    \includegraphics[width=0.95\columnwidth,height=0.52\textheight,keepaspectratio]{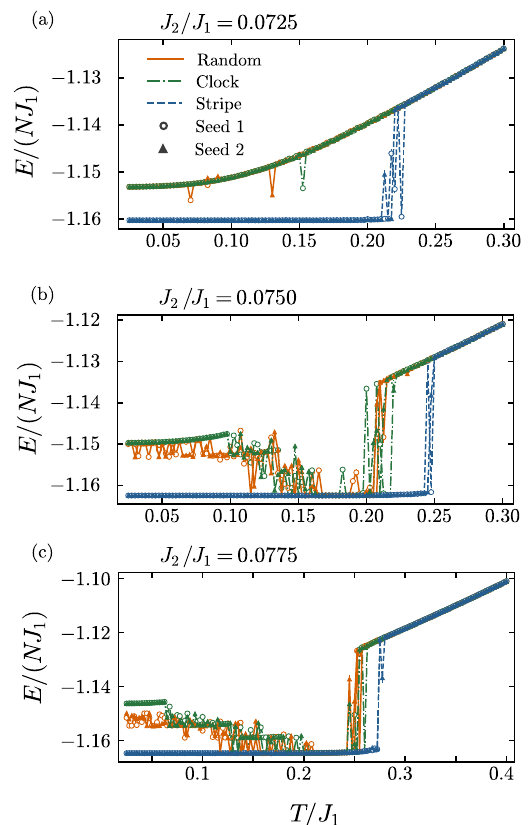}
    \caption{
        Energy per site, $E/(NJ_1)$, as a function of temperature
        at $\Gamma/J_1=0.6$ for $L=48$, where $N=L^2$.
        The value of $J_2/J_1$ is shown above each panel.
        Orange, green, and blue denote random, clock, and stripe initial states, respectively.
        Open circles and filled triangles show the two independent runs for each initial state.
        Error bars show one standard error estimated from the lot averages
(100 lots per run).
Where not visible, they are smaller than the symbols.
    }
    \label{fig:G0p6_energy_vs_T}
\end{figure}

Figure~\ref{fig:G0p6_energy_vs_T} shows the energy density $E/(NJ_1)$ as a
function of temperature for different choices of $J_2/J_1=0.0725-0.0775$,
which fall in the range where the first-order transition takes place.

\clearpage
\bibliography{references}

\begin{thebibliography}{55}%
\makeatletter
\providecommand \@ifxundefined [1]{%
 \@ifx{#1\undefined}
}%
\providecommand \@ifnum [1]{%
 \ifnum #1\expandafter \@firstoftwo
 \else \expandafter \@secondoftwo
 \fi
}%
\providecommand \@ifx [1]{%
 \ifx #1\expandafter \@firstoftwo
 \else \expandafter \@secondoftwo
 \fi
}%
\providecommand \natexlab [1]{#1}%
\providecommand \enquote  [1]{``#1''}%
\providecommand \bibnamefont  [1]{#1}%
\providecommand \bibfnamefont [1]{#1}%
\providecommand \citenamefont [1]{#1}%
\providecommand \href@noop [0]{\@secondoftwo}%
\providecommand \href [0]{\begingroup \@sanitize@url \@href}%
\providecommand \@href[1]{\@@startlink{#1}\@@href}%
\providecommand \@@href[1]{\endgroup#1\@@endlink}%
\providecommand \@sanitize@url [0]{\catcode `\\12\catcode `\$12\catcode `\&12\catcode `\#12\catcode `\^12\catcode `\_12\catcode `\%12\relax}%
\providecommand \@@startlink[1]{}%
\providecommand \@@endlink[0]{}%
\providecommand \url  [0]{\begingroup\@sanitize@url \@url }%
\providecommand \@url [1]{\endgroup\@href {#1}{\urlprefix }}%
\providecommand \urlprefix  [0]{URL }%
\providecommand \Eprint [0]{\href }%
\providecommand \doibase [0]{http://dx.doi.org/}%
\providecommand \selectlanguage [0]{\@gobble}%
\providecommand \bibinfo  [0]{\@secondoftwo}%
\providecommand \bibfield  [0]{\@secondoftwo}%
\providecommand \translation [1]{[#1]}%
\providecommand \BibitemOpen [0]{}%
\providecommand \bibitemStop [0]{}%
\providecommand \bibitemNoStop [0]{.\EOS\space}%
\providecommand \EOS [0]{\spacefactor3000\relax}%
\providecommand \BibitemShut  [1]{\csname bibitem#1\endcsname}%
\let\auto@bib@innerbib\@empty
\bibitem [{\citenamefont {Mendels}\ \emph {et~al.}(2007)\citenamefont {Mendels}, \citenamefont {Bert}, \citenamefont {de~Vries}, \citenamefont {Olariu}, \citenamefont {Harrison}, \citenamefont {Duc}, \citenamefont {Trombe}, \citenamefont {Lord}, \citenamefont {Amato},\ and\ \citenamefont {Baines}}]{Mendels2007}%
  \BibitemOpen
  \bibfield  {author} {\bibinfo {author} {\bibfnamefont {P.}~\bibnamefont {Mendels}}, \bibinfo {author} {\bibfnamefont {F.}~\bibnamefont {Bert}}, \bibinfo {author} {\bibfnamefont {M.~A.}\ \bibnamefont {de~Vries}}, \bibinfo {author} {\bibfnamefont {A.}~\bibnamefont {Olariu}}, \bibinfo {author} {\bibfnamefont {A.}~\bibnamefont {Harrison}}, \bibinfo {author} {\bibfnamefont {F.}~\bibnamefont {Duc}}, \bibinfo {author} {\bibfnamefont {J.~C.}\ \bibnamefont {Trombe}}, \bibinfo {author} {\bibfnamefont {J.~S.}\ \bibnamefont {Lord}}, \bibinfo {author} {\bibfnamefont {A.}~\bibnamefont {Amato}}, \ and\ \bibinfo {author} {\bibfnamefont {C.}~\bibnamefont {Baines}},\ }\href {\doibase 10.1103/PhysRevLett.98.077204} {\bibfield  {journal} {\bibinfo  {journal} {Phys. Rev. Lett.}\ }\textbf {\bibinfo {volume} {98}},\ \bibinfo {pages} {077204} (\bibinfo {year} {2007})}\BibitemShut {NoStop}%
\bibitem [{\citenamefont {Li}\ \emph {et~al.}(2015{\natexlab{a}})\citenamefont {Li}, \citenamefont {Liao}, \citenamefont {Zhang}, \citenamefont {Li}, \citenamefont {Jin}, \citenamefont {Ling}, \citenamefont {Zhang}, \citenamefont {Zou}, \citenamefont {Pi}, \citenamefont {Yang}, \citenamefont {Wang}, \citenamefont {Wu},\ and\ \citenamefont {Zhang}}]{Li2015}%
  \BibitemOpen
  \bibfield  {author} {\bibinfo {author} {\bibfnamefont {Y.}~\bibnamefont {Li}}, \bibinfo {author} {\bibfnamefont {H.}~\bibnamefont {Liao}}, \bibinfo {author} {\bibfnamefont {Z.}~\bibnamefont {Zhang}}, \bibinfo {author} {\bibfnamefont {S.}~\bibnamefont {Li}}, \bibinfo {author} {\bibfnamefont {F.}~\bibnamefont {Jin}}, \bibinfo {author} {\bibfnamefont {L.}~\bibnamefont {Ling}}, \bibinfo {author} {\bibfnamefont {L.}~\bibnamefont {Zhang}}, \bibinfo {author} {\bibfnamefont {Y.}~\bibnamefont {Zou}}, \bibinfo {author} {\bibfnamefont {L.}~\bibnamefont {Pi}}, \bibinfo {author} {\bibfnamefont {Z.}~\bibnamefont {Yang}}, \bibinfo {author} {\bibfnamefont {J.}~\bibnamefont {Wang}}, \bibinfo {author} {\bibfnamefont {Z.}~\bibnamefont {Wu}}, \ and\ \bibinfo {author} {\bibfnamefont {Q.}~\bibnamefont {Zhang}},\ }\href {\doibase 10.1038/srep16419} {\bibfield  {journal} {\bibinfo  {journal} {Scientific Reports}\ }\textbf {\bibinfo {volume} {5}} (\bibinfo {year} {2015}{\natexlab{a}}),\ 10.1038/srep16419}\BibitemShut {NoStop}%
\bibitem [{\citenamefont {Li}\ \emph {et~al.}(2015{\natexlab{b}})\citenamefont {Li}, \citenamefont {Chen}, \citenamefont {Tong}, \citenamefont {Pi}, \citenamefont {Liu}, \citenamefont {Yang}, \citenamefont {Wang},\ and\ \citenamefont {Zhang}}]{Li2015-2}%
  \BibitemOpen
  \bibfield  {author} {\bibinfo {author} {\bibfnamefont {Y.}~\bibnamefont {Li}}, \bibinfo {author} {\bibfnamefont {G.}~\bibnamefont {Chen}}, \bibinfo {author} {\bibfnamefont {W.}~\bibnamefont {Tong}}, \bibinfo {author} {\bibfnamefont {L.}~\bibnamefont {Pi}}, \bibinfo {author} {\bibfnamefont {J.}~\bibnamefont {Liu}}, \bibinfo {author} {\bibfnamefont {Z.}~\bibnamefont {Yang}}, \bibinfo {author} {\bibfnamefont {X.}~\bibnamefont {Wang}}, \ and\ \bibinfo {author} {\bibfnamefont {Q.}~\bibnamefont {Zhang}},\ }\href {\doibase 10.1103/PhysRevLett.115.167203} {\bibfield  {journal} {\bibinfo  {journal} {Phys. Rev. Lett.}\ }\textbf {\bibinfo {volume} {115}},\ \bibinfo {pages} {167203} (\bibinfo {year} {2015}{\natexlab{b}})}\BibitemShut {NoStop}%
\bibitem [{\citenamefont {Isakov}\ and\ \citenamefont {Moessner}(2003)}]{Isakov2003Interplay}%
  \BibitemOpen
  \bibfield  {author} {\bibinfo {author} {\bibfnamefont {S.~V.}\ \bibnamefont {Isakov}}\ and\ \bibinfo {author} {\bibfnamefont {R.}~\bibnamefont {Moessner}},\ }\href {\doibase 10.1103/PhysRevB.68.104409} {\bibfield  {journal} {\bibinfo  {journal} {Physical Review B}\ }\textbf {\bibinfo {volume} {68}},\ \bibinfo {pages} {104409} (\bibinfo {year} {2003})}\BibitemShut {NoStop}%
\bibitem [{\citenamefont {Rastelli}\ \emph {et~al.}(2005)\citenamefont {Rastelli}, \citenamefont {Regina},\ and\ \citenamefont {Tassi}}]{Rastelli2005TriangularIsing}%
  \BibitemOpen
  \bibfield  {author} {\bibinfo {author} {\bibfnamefont {E.}~\bibnamefont {Rastelli}}, \bibinfo {author} {\bibfnamefont {S.}~\bibnamefont {Regina}}, \ and\ \bibinfo {author} {\bibfnamefont {A.}~\bibnamefont {Tassi}},\ }\href {\doibase 10.1103/PhysRevB.71.174406} {\bibfield  {journal} {\bibinfo  {journal} {Physical Review B}\ }\textbf {\bibinfo {volume} {71}},\ \bibinfo {pages} {174406} (\bibinfo {year} {2005})}\BibitemShut {NoStop}%
\bibitem [{\citenamefont {Smerald}\ \emph {et~al.}(2016)\citenamefont {Smerald}, \citenamefont {Korshunov},\ and\ \citenamefont {Mila}}]{Smerald2016Topological}%
  \BibitemOpen
  \bibfield  {author} {\bibinfo {author} {\bibfnamefont {A.}~\bibnamefont {Smerald}}, \bibinfo {author} {\bibfnamefont {S.}~\bibnamefont {Korshunov}}, \ and\ \bibinfo {author} {\bibfnamefont {F.}~\bibnamefont {Mila}},\ }\href {\doibase 10.1103/PhysRevLett.116.197201} {\bibfield  {journal} {\bibinfo  {journal} {Physical Review Letters}\ }\textbf {\bibinfo {volume} {116}},\ \bibinfo {pages} {197201} (\bibinfo {year} {2016})}\BibitemShut {NoStop}%
\bibitem [{\citenamefont {Dai}\ \emph {et~al.}(2021)\citenamefont {Dai}, \citenamefont {Zhang}, \citenamefont {Xie}, \citenamefont {Duan}, \citenamefont {Gao}, \citenamefont {Zhu}, \citenamefont {Feng}, \citenamefont {Tao}, \citenamefont {Huang}, \citenamefont {Cao}, \citenamefont {Podlesnyak}, \citenamefont {Granroth}, \citenamefont {Everett}, \citenamefont {Neuefeind}, \citenamefont {Voneshen}, \citenamefont {Wang}, \citenamefont {Tan}, \citenamefont {Morosan}, \citenamefont {Wang}, \citenamefont {Lin}, \citenamefont {Shu}, \citenamefont {Chen}, \citenamefont {Guo}, \citenamefont {Lu},\ and\ \citenamefont {Dai}}]{Dai2021}%
  \BibitemOpen
  \bibfield  {author} {\bibinfo {author} {\bibfnamefont {P.-L.}\ \bibnamefont {Dai}}, \bibinfo {author} {\bibfnamefont {G.}~\bibnamefont {Zhang}}, \bibinfo {author} {\bibfnamefont {Y.}~\bibnamefont {Xie}}, \bibinfo {author} {\bibfnamefont {C.}~\bibnamefont {Duan}}, \bibinfo {author} {\bibfnamefont {Y.}~\bibnamefont {Gao}}, \bibinfo {author} {\bibfnamefont {Z.}~\bibnamefont {Zhu}}, \bibinfo {author} {\bibfnamefont {E.}~\bibnamefont {Feng}}, \bibinfo {author} {\bibfnamefont {Z.}~\bibnamefont {Tao}}, \bibinfo {author} {\bibfnamefont {C.-L.}\ \bibnamefont {Huang}}, \bibinfo {author} {\bibfnamefont {H.}~\bibnamefont {Cao}}, \bibinfo {author} {\bibfnamefont {A.}~\bibnamefont {Podlesnyak}}, \bibinfo {author} {\bibfnamefont {G.~E.}\ \bibnamefont {Granroth}}, \bibinfo {author} {\bibfnamefont {M.~S.}\ \bibnamefont {Everett}}, \bibinfo {author} {\bibfnamefont {J.~C.}\ \bibnamefont {Neuefeind}}, \bibinfo {author} {\bibfnamefont {D.}~\bibnamefont {Voneshen}}, \bibinfo {author} {\bibfnamefont {S.}~\bibnamefont {Wang}},
  \bibinfo {author} {\bibfnamefont {G.}~\bibnamefont {Tan}}, \bibinfo {author} {\bibfnamefont {E.}~\bibnamefont {Morosan}}, \bibinfo {author} {\bibfnamefont {X.}~\bibnamefont {Wang}}, \bibinfo {author} {\bibfnamefont {H.-Q.}\ \bibnamefont {Lin}}, \bibinfo {author} {\bibfnamefont {L.}~\bibnamefont {Shu}}, \bibinfo {author} {\bibfnamefont {G.}~\bibnamefont {Chen}}, \bibinfo {author} {\bibfnamefont {Y.}~\bibnamefont {Guo}}, \bibinfo {author} {\bibfnamefont {X.}~\bibnamefont {Lu}}, \ and\ \bibinfo {author} {\bibfnamefont {P.}~\bibnamefont {Dai}},\ }\href {\doibase 10.1103/PhysRevX.11.021044} {\bibfield  {journal} {\bibinfo  {journal} {Phys. Rev. X}\ }\textbf {\bibinfo {volume} {11}},\ \bibinfo {pages} {021044} (\bibinfo {year} {2021})}\BibitemShut {NoStop}%
\bibitem [{\citenamefont {Scheie}\ \emph {et~al.}(2023)\citenamefont {Scheie}, \citenamefont {Ghioldi}, \citenamefont {Xing}, \citenamefont {Paddison}, \citenamefont {Sherman}, \citenamefont {Dupont}, \citenamefont {Sanjeewa}, \citenamefont {Lee}, \citenamefont {Woods}, \citenamefont {Abernathy}, \citenamefont {Pajerowski}, \citenamefont {Williams}, \citenamefont {Zhang}, \citenamefont {Manuel}, \citenamefont {Trumper}, \citenamefont {Pemmaraju}, \citenamefont {Sefat}, \citenamefont {Parker}, \citenamefont {Devereaux}, \citenamefont {Movshovich}, \citenamefont {Moore}, \citenamefont {Batista},\ and\ \citenamefont {Tennant}}]{Scheie2023}%
  \BibitemOpen
  \bibfield  {author} {\bibinfo {author} {\bibfnamefont {A.~O.}\ \bibnamefont {Scheie}}, \bibinfo {author} {\bibfnamefont {E.~A.}\ \bibnamefont {Ghioldi}}, \bibinfo {author} {\bibfnamefont {J.}~\bibnamefont {Xing}}, \bibinfo {author} {\bibfnamefont {J.~A.~M.}\ \bibnamefont {Paddison}}, \bibinfo {author} {\bibfnamefont {N.~E.}\ \bibnamefont {Sherman}}, \bibinfo {author} {\bibfnamefont {M.}~\bibnamefont {Dupont}}, \bibinfo {author} {\bibfnamefont {L.~D.}\ \bibnamefont {Sanjeewa}}, \bibinfo {author} {\bibfnamefont {S.}~\bibnamefont {Lee}}, \bibinfo {author} {\bibfnamefont {A.~J.}\ \bibnamefont {Woods}}, \bibinfo {author} {\bibfnamefont {D.}~\bibnamefont {Abernathy}}, \bibinfo {author} {\bibfnamefont {D.~M.}\ \bibnamefont {Pajerowski}}, \bibinfo {author} {\bibfnamefont {T.~J.}\ \bibnamefont {Williams}}, \bibinfo {author} {\bibfnamefont {S.-S.}\ \bibnamefont {Zhang}}, \bibinfo {author} {\bibfnamefont {L.~O.}\ \bibnamefont {Manuel}}, \bibinfo {author} {\bibfnamefont {A.~E.}\ \bibnamefont {Trumper}}, \bibinfo
  {author} {\bibfnamefont {C.~D.}\ \bibnamefont {Pemmaraju}}, \bibinfo {author} {\bibfnamefont {A.~S.}\ \bibnamefont {Sefat}}, \bibinfo {author} {\bibfnamefont {D.~S.}\ \bibnamefont {Parker}}, \bibinfo {author} {\bibfnamefont {T.~P.}\ \bibnamefont {Devereaux}}, \bibinfo {author} {\bibfnamefont {R.}~\bibnamefont {Movshovich}}, \bibinfo {author} {\bibfnamefont {J.~E.}\ \bibnamefont {Moore}}, \bibinfo {author} {\bibfnamefont {C.~D.}\ \bibnamefont {Batista}}, \ and\ \bibinfo {author} {\bibfnamefont {D.~A.}\ \bibnamefont {Tennant}},\ }\href {\doibase 10.1038/s41567-023-02259-1} {\bibfield  {journal} {\bibinfo  {journal} {Nature Physics}\ }\textbf {\bibinfo {volume} {20}},\ \bibinfo {pages} {74–81} (\bibinfo {year} {2023})}\BibitemShut {NoStop}%
\bibitem [{\citenamefont {Ranjith}\ \emph {et~al.}(2019)\citenamefont {Ranjith}, \citenamefont {Luther}, \citenamefont {Reimann}, \citenamefont {Schmidt}, \citenamefont {Schlender}, \citenamefont {Sichelschmidt}, \citenamefont {Yasuoka}, \citenamefont {Strydom}, \citenamefont {Skourski}, \citenamefont {Wosnitza}, \citenamefont {K{\"u}hne}, \citenamefont {Doert},\ and\ \citenamefont {Baenitz}}]{Ranjith2019}%
  \BibitemOpen
  \bibfield  {author} {\bibinfo {author} {\bibfnamefont {K.~M.}\ \bibnamefont {Ranjith}}, \bibinfo {author} {\bibfnamefont {S.}~\bibnamefont {Luther}}, \bibinfo {author} {\bibfnamefont {T.}~\bibnamefont {Reimann}}, \bibinfo {author} {\bibfnamefont {B.}~\bibnamefont {Schmidt}}, \bibinfo {author} {\bibfnamefont {P.}~\bibnamefont {Schlender}}, \bibinfo {author} {\bibfnamefont {J.}~\bibnamefont {Sichelschmidt}}, \bibinfo {author} {\bibfnamefont {H.}~\bibnamefont {Yasuoka}}, \bibinfo {author} {\bibfnamefont {A.~M.}\ \bibnamefont {Strydom}}, \bibinfo {author} {\bibfnamefont {Y.}~\bibnamefont {Skourski}}, \bibinfo {author} {\bibfnamefont {J.}~\bibnamefont {Wosnitza}}, \bibinfo {author} {\bibfnamefont {H.}~\bibnamefont {K{\"u}hne}}, \bibinfo {author} {\bibfnamefont {T.}~\bibnamefont {Doert}}, \ and\ \bibinfo {author} {\bibfnamefont {M.}~\bibnamefont {Baenitz}},\ }\href {\doibase 10.1103/PhysRevB.100.224417} {\bibfield  {journal} {\bibinfo  {journal} {Phys. Rev. B}\ }\textbf {\bibinfo {volume} {100}},\ \bibinfo
  {pages} {224417} (\bibinfo {year} {2019})}\BibitemShut {NoStop}%
\bibitem [{\citenamefont {Zhang}\ \emph {et~al.}(2021)\citenamefont {Zhang}, \citenamefont {Ma}, \citenamefont {Li}, \citenamefont {Wang}, \citenamefont {Adroja}, \citenamefont {Perring}, \citenamefont {Liu}, \citenamefont {Jin}, \citenamefont {Ji}, \citenamefont {Wang}, \citenamefont {Kamiya}, \citenamefont {Wang}, \citenamefont {Ma},\ and\ \citenamefont {Zhang}}]{Zhang2021}%
  \BibitemOpen
  \bibfield  {author} {\bibinfo {author} {\bibfnamefont {Z.}~\bibnamefont {Zhang}}, \bibinfo {author} {\bibfnamefont {X.}~\bibnamefont {Ma}}, \bibinfo {author} {\bibfnamefont {J.}~\bibnamefont {Li}}, \bibinfo {author} {\bibfnamefont {G.}~\bibnamefont {Wang}}, \bibinfo {author} {\bibfnamefont {D.~T.}\ \bibnamefont {Adroja}}, \bibinfo {author} {\bibfnamefont {T.~P.}\ \bibnamefont {Perring}}, \bibinfo {author} {\bibfnamefont {W.}~\bibnamefont {Liu}}, \bibinfo {author} {\bibfnamefont {F.}~\bibnamefont {Jin}}, \bibinfo {author} {\bibfnamefont {J.}~\bibnamefont {Ji}}, \bibinfo {author} {\bibfnamefont {Y.}~\bibnamefont {Wang}}, \bibinfo {author} {\bibfnamefont {Y.}~\bibnamefont {Kamiya}}, \bibinfo {author} {\bibfnamefont {X.}~\bibnamefont {Wang}}, \bibinfo {author} {\bibfnamefont {J.}~\bibnamefont {Ma}}, \ and\ \bibinfo {author} {\bibfnamefont {Q.}~\bibnamefont {Zhang}},\ }\href {\doibase 10.1103/PhysRevB.103.035144} {\bibfield  {journal} {\bibinfo  {journal} {Phys. Rev. B}\ }\textbf {\bibinfo {volume} {103}},\
  \bibinfo {pages} {035144} (\bibinfo {year} {2021})}\BibitemShut {NoStop}%
\bibitem [{\citenamefont {Cheng}\ \emph {et~al.}(2024)\citenamefont {Cheng}, \citenamefont {Chen}, \citenamefont {Huang},\ and\ \citenamefont {Wu}}]{Cheng2024}%
  \BibitemOpen
  \bibfield  {author} {\bibinfo {author} {\bibfnamefont {Z.}~\bibnamefont {Cheng}}, \bibinfo {author} {\bibfnamefont {H.}~\bibnamefont {Chen}}, \bibinfo {author} {\bibfnamefont {S.}~\bibnamefont {Huang}}, \ and\ \bibinfo {author} {\bibfnamefont {Y.}~\bibnamefont {Wu}},\ }\href {\doibase 10.1103/PhysRevB.109.104431} {\bibfield  {journal} {\bibinfo  {journal} {Phys. Rev. B}\ }\textbf {\bibinfo {volume} {109}},\ \bibinfo {pages} {104431} (\bibinfo {year} {2024})}\BibitemShut {NoStop}%
\bibitem [{\citenamefont {Annaberdiyev}\ \emph {et~al.}(2023)\citenamefont {Annaberdiyev}, \citenamefont {Mandal}, \citenamefont {Mitas}, \citenamefont {Krogel},\ and\ \citenamefont {Ganesh}}]{Annaberdiyev2023}%
  \BibitemOpen
  \bibfield  {author} {\bibinfo {author} {\bibfnamefont {A.}~\bibnamefont {Annaberdiyev}}, \bibinfo {author} {\bibfnamefont {S.}~\bibnamefont {Mandal}}, \bibinfo {author} {\bibfnamefont {L.}~\bibnamefont {Mitas}}, \bibinfo {author} {\bibfnamefont {J.~T.}\ \bibnamefont {Krogel}}, \ and\ \bibinfo {author} {\bibfnamefont {P.}~\bibnamefont {Ganesh}},\ }\href {\doibase 10.1038/s41535-023-00583-6} {\bibfield  {journal} {\bibinfo  {journal} {npj Quantum Materials}\ }\textbf {\bibinfo {volume} {8}} (\bibinfo {year} {2023}),\ 10.1038/s41535-023-00583-6}\BibitemShut {NoStop}%
\bibitem [{\citenamefont {Pocs}\ \emph {et~al.}(2021)\citenamefont {Pocs}, \citenamefont {Siegfried}, \citenamefont {Xing}, \citenamefont {Sefat}, \citenamefont {Hermele}, \citenamefont {Normand},\ and\ \citenamefont {Lee}}]{Pocs2021}%
  \BibitemOpen
  \bibfield  {author} {\bibinfo {author} {\bibfnamefont {C.~A.}\ \bibnamefont {Pocs}}, \bibinfo {author} {\bibfnamefont {P.~E.}\ \bibnamefont {Siegfried}}, \bibinfo {author} {\bibfnamefont {J.}~\bibnamefont {Xing}}, \bibinfo {author} {\bibfnamefont {A.~S.}\ \bibnamefont {Sefat}}, \bibinfo {author} {\bibfnamefont {M.}~\bibnamefont {Hermele}}, \bibinfo {author} {\bibfnamefont {B.}~\bibnamefont {Normand}}, \ and\ \bibinfo {author} {\bibfnamefont {M.}~\bibnamefont {Lee}},\ }\href {\doibase 10.1103/PhysRevResearch.3.043202} {\bibfield  {journal} {\bibinfo  {journal} {Phys. Rev. Res.}\ }\textbf {\bibinfo {volume} {3}},\ \bibinfo {pages} {043202} (\bibinfo {year} {2021})}\BibitemShut {NoStop}%
\bibitem [{\citenamefont {Villanova}\ \emph {et~al.}(2023)\citenamefont {Villanova}, \citenamefont {Scheie}, \citenamefont {Tennant}, \citenamefont {Okamoto},\ and\ \citenamefont {Berlijn}}]{Villanova2023}%
  \BibitemOpen
  \bibfield  {author} {\bibinfo {author} {\bibfnamefont {J.~W.}\ \bibnamefont {Villanova}}, \bibinfo {author} {\bibfnamefont {A.~O.}\ \bibnamefont {Scheie}}, \bibinfo {author} {\bibfnamefont {D.~A.}\ \bibnamefont {Tennant}}, \bibinfo {author} {\bibfnamefont {S.}~\bibnamefont {Okamoto}}, \ and\ \bibinfo {author} {\bibfnamefont {T.}~\bibnamefont {Berlijn}},\ }\href {\doibase 10.1103/PhysRevResearch.5.033050} {\bibfield  {journal} {\bibinfo  {journal} {Phys. Rev. Res.}\ }\textbf {\bibinfo {volume} {5}},\ \bibinfo {pages} {033050} (\bibinfo {year} {2023})}\BibitemShut {NoStop}%
\bibitem [{\citenamefont {Kaneko}\ \emph {et~al.}(2014)\citenamefont {Kaneko}, \citenamefont {Morita},\ and\ \citenamefont {Imada}}]{Kaneko2014GaplessSpinLiquid}%
  \BibitemOpen
  \bibfield  {author} {\bibinfo {author} {\bibfnamefont {R.}~\bibnamefont {Kaneko}}, \bibinfo {author} {\bibfnamefont {S.}~\bibnamefont {Morita}}, \ and\ \bibinfo {author} {\bibfnamefont {M.}~\bibnamefont {Imada}},\ }\href {\doibase 10.7566/JPSJ.83.093707} {\bibfield  {journal} {\bibinfo  {journal} {Journal of the Physical Society of Japan}\ }\textbf {\bibinfo {volume} {83}},\ \bibinfo {pages} {093707} (\bibinfo {year} {2014})},\ \Eprint {http://arxiv.org/abs/1407.0318} {arXiv:1407.0318 [cond-mat.str-el]} \BibitemShut {NoStop}%
\bibitem [{\citenamefont {Zhu}\ and\ \citenamefont {White}(2015)}]{ZhuWhite2015SpinLiquid}%
  \BibitemOpen
  \bibfield  {author} {\bibinfo {author} {\bibfnamefont {Z.}~\bibnamefont {Zhu}}\ and\ \bibinfo {author} {\bibfnamefont {S.~R.}\ \bibnamefont {White}},\ }\href {\doibase 10.1103/PhysRevB.92.041105} {\bibfield  {journal} {\bibinfo  {journal} {Physical Review B}\ }\textbf {\bibinfo {volume} {92}},\ \bibinfo {pages} {041105} (\bibinfo {year} {2015})}\BibitemShut {NoStop}%
\bibitem [{\citenamefont {Hu}\ \emph {et~al.}(2015)\citenamefont {Hu}, \citenamefont {Gong}, \citenamefont {Zhu},\ and\ \citenamefont {Sheng}}]{Hu2015CompetingSpinLiquids}%
  \BibitemOpen
  \bibfield  {author} {\bibinfo {author} {\bibfnamefont {W.-J.}\ \bibnamefont {Hu}}, \bibinfo {author} {\bibfnamefont {S.-S.}\ \bibnamefont {Gong}}, \bibinfo {author} {\bibfnamefont {W.}~\bibnamefont {Zhu}}, \ and\ \bibinfo {author} {\bibfnamefont {D.~N.}\ \bibnamefont {Sheng}},\ }\href {\doibase 10.1103/PhysRevB.92.140403} {\bibfield  {journal} {\bibinfo  {journal} {Physical Review B}\ }\textbf {\bibinfo {volume} {92}},\ \bibinfo {pages} {140403} (\bibinfo {year} {2015})}\BibitemShut {NoStop}%
\bibitem [{\citenamefont {Hu}\ \emph {et~al.}(2019)\citenamefont {Hu}, \citenamefont {Zhu}, \citenamefont {Eggert},\ and\ \citenamefont {He}}]{Hu2019DiracSpinLiquid}%
  \BibitemOpen
  \bibfield  {author} {\bibinfo {author} {\bibfnamefont {S.}~\bibnamefont {Hu}}, \bibinfo {author} {\bibfnamefont {W.}~\bibnamefont {Zhu}}, \bibinfo {author} {\bibfnamefont {S.}~\bibnamefont {Eggert}}, \ and\ \bibinfo {author} {\bibfnamefont {Y.-C.}\ \bibnamefont {He}},\ }\href {\doibase 10.1103/PhysRevLett.123.207203} {\bibfield  {journal} {\bibinfo  {journal} {Physical Review Letters}\ }\textbf {\bibinfo {volume} {123}},\ \bibinfo {pages} {207203} (\bibinfo {year} {2019})}\BibitemShut {NoStop}%
\bibitem [{\citenamefont {Wietek}\ \emph {et~al.}(2024)\citenamefont {Wietek}, \citenamefont {Capponi},\ and\ \citenamefont {L{\"a}uchli}}]{Wietek2024QED3}%
  \BibitemOpen
  \bibfield  {author} {\bibinfo {author} {\bibfnamefont {A.}~\bibnamefont {Wietek}}, \bibinfo {author} {\bibfnamefont {S.}~\bibnamefont {Capponi}}, \ and\ \bibinfo {author} {\bibfnamefont {A.~M.}\ \bibnamefont {L{\"a}uchli}},\ }\href {\doibase 10.1103/PhysRevX.14.021010} {\bibfield  {journal} {\bibinfo  {journal} {Physical Review X}\ }\textbf {\bibinfo {volume} {14}},\ \bibinfo {pages} {021010} (\bibinfo {year} {2024})}\BibitemShut {NoStop}%
\bibitem [{\citenamefont {Budaraju}\ \emph {et~al.}(2025)\citenamefont {Budaraju}, \citenamefont {Parola}, \citenamefont {Iqbal}, \citenamefont {Becca},\ and\ \citenamefont {Poilblanc}}]{Budaraju2025Monopoles}%
  \BibitemOpen
  \bibfield  {author} {\bibinfo {author} {\bibfnamefont {S.}~\bibnamefont {Budaraju}}, \bibinfo {author} {\bibfnamefont {A.}~\bibnamefont {Parola}}, \bibinfo {author} {\bibfnamefont {Y.}~\bibnamefont {Iqbal}}, \bibinfo {author} {\bibfnamefont {F.}~\bibnamefont {Becca}}, \ and\ \bibinfo {author} {\bibfnamefont {D.}~\bibnamefont {Poilblanc}},\ }\href {\doibase 10.1103/PhysRevB.111.125150} {\bibfield  {journal} {\bibinfo  {journal} {Physical Review B}\ }\textbf {\bibinfo {volume} {111}},\ \bibinfo {pages} {125150} (\bibinfo {year} {2025})}\BibitemShut {NoStop}%
\bibitem [{\citenamefont {Jiang}\ \emph {et~al.}(2026)\citenamefont {Jiang}, \citenamefont {White}, \citenamefont {Kivelson},\ and\ \citenamefont {Jiang}}]{Jiang2026CompetingStates}%
  \BibitemOpen
  \bibfield  {author} {\bibinfo {author} {\bibfnamefont {S.}~\bibnamefont {Jiang}}, \bibinfo {author} {\bibfnamefont {S.~R.}\ \bibnamefont {White}}, \bibinfo {author} {\bibfnamefont {S.~A.}\ \bibnamefont {Kivelson}}, \ and\ \bibinfo {author} {\bibfnamefont {H.-C.}\ \bibnamefont {Jiang}},\ }\href {\doibase 10.1103/zmnz-tkq2} {\bibfield  {journal} {\bibinfo  {journal} {Physical Review Letters}\ }\textbf {\bibinfo {volume} {137}},\ \bibinfo {pages} {056703} (\bibinfo {year} {2026})}\BibitemShut {NoStop}%
\bibitem [{\citenamefont {Kovalska}\ \emph {et~al.}(2026)\citenamefont {Kovalska}, \citenamefont {Pag{\`e}s~Fontanella}, \citenamefont {Schneider}, \citenamefont {Tu},\ and\ \citenamefont {von Delft}}]{Kovalska2026Quasidegenerate}%
  \BibitemOpen
  \bibfield  {author} {\bibinfo {author} {\bibfnamefont {O.}~\bibnamefont {Kovalska}}, \bibinfo {author} {\bibfnamefont {E.}~\bibnamefont {Pag{\`e}s~Fontanella}}, \bibinfo {author} {\bibfnamefont {B.}~\bibnamefont {Schneider}}, \bibinfo {author} {\bibfnamefont {H.-H.}\ \bibnamefont {Tu}}, \ and\ \bibinfo {author} {\bibfnamefont {J.}~\bibnamefont {von Delft}},\ }\href {\doibase 10.1103/cljk-jcq3} {\bibfield  {journal} {\bibinfo  {journal} {Physical Review B}\ }\textbf {\bibinfo {volume} {114}},\ \bibinfo {pages} {225105} (\bibinfo {year} {2026})}\BibitemShut {NoStop}%
\bibitem [{\citenamefont {Cevallos}\ \emph {et~al.}(2018)\citenamefont {Cevallos}, \citenamefont {Stolze}, \citenamefont {Kong},\ and\ \citenamefont {Cava}}]{Cevallos2018TmMgGaO4}%
  \BibitemOpen
  \bibfield  {author} {\bibinfo {author} {\bibfnamefont {F.~A.}\ \bibnamefont {Cevallos}}, \bibinfo {author} {\bibfnamefont {K.}~\bibnamefont {Stolze}}, \bibinfo {author} {\bibfnamefont {T.}~\bibnamefont {Kong}}, \ and\ \bibinfo {author} {\bibfnamefont {R.~J.}\ \bibnamefont {Cava}},\ }\href {\doibase 10.1016/j.materresbull.2018.04.042} {\bibfield  {journal} {\bibinfo  {journal} {Materials Research Bulletin}\ }\textbf {\bibinfo {volume} {105}},\ \bibinfo {pages} {154} (\bibinfo {year} {2018})}\BibitemShut {NoStop}%
\bibitem [{\citenamefont {Liu}\ \emph {et~al.}(2020)\citenamefont {Liu}, \citenamefont {Huang},\ and\ \citenamefont {Chen}}]{Liu2020IntrinsicIsing}%
  \BibitemOpen
  \bibfield  {author} {\bibinfo {author} {\bibfnamefont {C.}~\bibnamefont {Liu}}, \bibinfo {author} {\bibfnamefont {C.-J.}\ \bibnamefont {Huang}}, \ and\ \bibinfo {author} {\bibfnamefont {G.}~\bibnamefont {Chen}},\ }\href {\doibase 10.1103/PhysRevResearch.2.043013} {\bibfield  {journal} {\bibinfo  {journal} {Physical Review Research}\ }\textbf {\bibinfo {volume} {2}},\ \bibinfo {pages} {043013} (\bibinfo {year} {2020})}\BibitemShut {NoStop}%
\bibitem [{\citenamefont {Shen}\ \emph {et~al.}(2019)\citenamefont {Shen}, \citenamefont {Liu}, \citenamefont {Qin}, \citenamefont {Shen}, \citenamefont {Li}, \citenamefont {Bewley}, \citenamefont {Schneidewind}, \citenamefont {Chen},\ and\ \citenamefont {Zhao}}]{Shen2019TmMgGaO4}%
  \BibitemOpen
  \bibfield  {author} {\bibinfo {author} {\bibfnamefont {Y.}~\bibnamefont {Shen}}, \bibinfo {author} {\bibfnamefont {C.}~\bibnamefont {Liu}}, \bibinfo {author} {\bibfnamefont {Y.}~\bibnamefont {Qin}}, \bibinfo {author} {\bibfnamefont {S.}~\bibnamefont {Shen}}, \bibinfo {author} {\bibfnamefont {Y.-D.}\ \bibnamefont {Li}}, \bibinfo {author} {\bibfnamefont {R.}~\bibnamefont {Bewley}}, \bibinfo {author} {\bibfnamefont {A.}~\bibnamefont {Schneidewind}}, \bibinfo {author} {\bibfnamefont {G.}~\bibnamefont {Chen}}, \ and\ \bibinfo {author} {\bibfnamefont {J.}~\bibnamefont {Zhao}},\ }\href {\doibase 10.1038/s41467-019-12410-3} {\bibfield  {journal} {\bibinfo  {journal} {Nature Communications}\ }\textbf {\bibinfo {volume} {10}},\ \bibinfo {pages} {4530} (\bibinfo {year} {2019})}\BibitemShut {NoStop}%
\bibitem [{\citenamefont {Ennis}\ \emph {et~al.}(2026)\citenamefont {Ennis}, \citenamefont {Bag}, \citenamefont {Cookmeyer}, \citenamefont {Stone}, \citenamefont {Kolesnikov}, \citenamefont {Hong}, \citenamefont {Balents},\ and\ \citenamefont {Haravifard}}]{Ennis2026TmZn2GaO5}%
  \BibitemOpen
  \bibfield  {author} {\bibinfo {author} {\bibfnamefont {M.}~\bibnamefont {Ennis}}, \bibinfo {author} {\bibfnamefont {R.}~\bibnamefont {Bag}}, \bibinfo {author} {\bibfnamefont {T.}~\bibnamefont {Cookmeyer}}, \bibinfo {author} {\bibfnamefont {M.~B.}\ \bibnamefont {Stone}}, \bibinfo {author} {\bibfnamefont {A.~I.}\ \bibnamefont {Kolesnikov}}, \bibinfo {author} {\bibfnamefont {T.}~\bibnamefont {Hong}}, \bibinfo {author} {\bibfnamefont {L.}~\bibnamefont {Balents}}, \ and\ \bibinfo {author} {\bibfnamefont {S.}~\bibnamefont {Haravifard}},\ }\href {\doibase 10.1103/vhv1-pz6q} {\bibfield  {journal} {\bibinfo  {journal} {Physical Review Letters}\ }\textbf {\bibinfo {volume} {136}},\ \bibinfo {pages} {256707} (\bibinfo {year} {2026})}\BibitemShut {NoStop}%
\bibitem [{\citenamefont {Li}\ \emph {et~al.}(2026)\citenamefont {Li}, \citenamefont {Duan}, \citenamefont {Wen}, \citenamefont {Zhong},\ and\ \citenamefont {Guo}}]{Li2026TmZnGaO4}%
  \BibitemOpen
  \bibfield  {author} {\bibinfo {author} {\bibfnamefont {Z.}~\bibnamefont {Li}}, \bibinfo {author} {\bibfnamefont {Q.}~\bibnamefont {Duan}}, \bibinfo {author} {\bibfnamefont {B.}~\bibnamefont {Wen}}, \bibinfo {author} {\bibfnamefont {R.}~\bibnamefont {Zhong}}, \ and\ \bibinfo {author} {\bibfnamefont {S.}~\bibnamefont {Guo}},\ }\href {\doibase 10.48550/arXiv.2606.10980} {\bibfield  {journal} {\bibinfo  {journal} {arXiv preprint arXiv:2606.10980}\ } (\bibinfo {year} {2026}),\ 10.48550/arXiv.2606.10980},\ \Eprint {http://arxiv.org/abs/2606.10980} {arXiv:2606.10980 [cond-mat.str-el]} \BibitemShut {NoStop}%
\bibitem [{\citenamefont {Hu}\ \emph {et~al.}(2020)\citenamefont {Hu}, \citenamefont {Ma}, \citenamefont {Liao}, \citenamefont {Li}, \citenamefont {Ma}, \citenamefont {Cui}, \citenamefont {Shangguan}, \citenamefont {Huang}, \citenamefont {Qi}, \citenamefont {Li}, \citenamefont {Meng}, \citenamefont {Wen},\ and\ \citenamefont {Yu}}]{Hu2020BKTEvidence}%
  \BibitemOpen
  \bibfield  {author} {\bibinfo {author} {\bibfnamefont {Z.}~\bibnamefont {Hu}}, \bibinfo {author} {\bibfnamefont {Z.}~\bibnamefont {Ma}}, \bibinfo {author} {\bibfnamefont {Y.-D.}\ \bibnamefont {Liao}}, \bibinfo {author} {\bibfnamefont {H.}~\bibnamefont {Li}}, \bibinfo {author} {\bibfnamefont {C.}~\bibnamefont {Ma}}, \bibinfo {author} {\bibfnamefont {Y.}~\bibnamefont {Cui}}, \bibinfo {author} {\bibfnamefont {Y.}~\bibnamefont {Shangguan}}, \bibinfo {author} {\bibfnamefont {Z.}~\bibnamefont {Huang}}, \bibinfo {author} {\bibfnamefont {Y.}~\bibnamefont {Qi}}, \bibinfo {author} {\bibfnamefont {W.}~\bibnamefont {Li}}, \bibinfo {author} {\bibfnamefont {Z.~Y.}\ \bibnamefont {Meng}}, \bibinfo {author} {\bibfnamefont {J.}~\bibnamefont {Wen}}, \ and\ \bibinfo {author} {\bibfnamefont {W.}~\bibnamefont {Yu}},\ }\href {\doibase 10.1038/s41467-020-19380-x} {\bibfield  {journal} {\bibinfo  {journal} {Nature Communications}\ }\textbf {\bibinfo {volume} {11}},\ \bibinfo {pages} {5631} (\bibinfo {year} {2020})}\BibitemShut
  {NoStop}%
\bibitem [{\citenamefont {Dun}\ \emph {et~al.}(2021)\citenamefont {Dun}, \citenamefont {Daum}, \citenamefont {Baral}, \citenamefont {Fischer}, \citenamefont {Cao}, \citenamefont {Liu}, \citenamefont {Stone}, \citenamefont {Rodriguez-Rivera}, \citenamefont {Choi}, \citenamefont {Huang}, \citenamefont {Zhou}, \citenamefont {Mourigal},\ and\ \citenamefont {Frandsen}}]{Dun2021NeutronKT}%
  \BibitemOpen
  \bibfield  {author} {\bibinfo {author} {\bibfnamefont {Z.}~\bibnamefont {Dun}}, \bibinfo {author} {\bibfnamefont {M.}~\bibnamefont {Daum}}, \bibinfo {author} {\bibfnamefont {R.}~\bibnamefont {Baral}}, \bibinfo {author} {\bibfnamefont {H.~E.}\ \bibnamefont {Fischer}}, \bibinfo {author} {\bibfnamefont {H.}~\bibnamefont {Cao}}, \bibinfo {author} {\bibfnamefont {Y.}~\bibnamefont {Liu}}, \bibinfo {author} {\bibfnamefont {M.~B.}\ \bibnamefont {Stone}}, \bibinfo {author} {\bibfnamefont {J.~A.}\ \bibnamefont {Rodriguez-Rivera}}, \bibinfo {author} {\bibfnamefont {E.~S.}\ \bibnamefont {Choi}}, \bibinfo {author} {\bibfnamefont {Q.}~\bibnamefont {Huang}}, \bibinfo {author} {\bibfnamefont {H.}~\bibnamefont {Zhou}}, \bibinfo {author} {\bibfnamefont {M.}~\bibnamefont {Mourigal}}, \ and\ \bibinfo {author} {\bibfnamefont {B.~A.}\ \bibnamefont {Frandsen}},\ }\href {\doibase 10.1103/PhysRevB.103.064424} {\bibfield  {journal} {\bibinfo  {journal} {Physical Review B}\ }\textbf {\bibinfo {volume} {103}},\ \bibinfo {pages}
  {064424} (\bibinfo {year} {2021})}\BibitemShut {NoStop}%
\bibitem [{\citenamefont {Li}\ \emph {et~al.}(2020{\natexlab{a}})\citenamefont {Li}, \citenamefont {Liao}, \citenamefont {Chen}, \citenamefont {Zeng}, \citenamefont {Sheng}, \citenamefont {Qi}, \citenamefont {Meng},\ and\ \citenamefont {Li}}]{Li2020KTMelting}%
  \BibitemOpen
  \bibfield  {author} {\bibinfo {author} {\bibfnamefont {H.}~\bibnamefont {Li}}, \bibinfo {author} {\bibfnamefont {Y.~D.}\ \bibnamefont {Liao}}, \bibinfo {author} {\bibfnamefont {B.-B.}\ \bibnamefont {Chen}}, \bibinfo {author} {\bibfnamefont {X.-T.}\ \bibnamefont {Zeng}}, \bibinfo {author} {\bibfnamefont {X.-L.}\ \bibnamefont {Sheng}}, \bibinfo {author} {\bibfnamefont {Y.}~\bibnamefont {Qi}}, \bibinfo {author} {\bibfnamefont {Z.~Y.}\ \bibnamefont {Meng}}, \ and\ \bibinfo {author} {\bibfnamefont {W.}~\bibnamefont {Li}},\ }\href {\doibase 10.1038/s41467-020-14907-8} {\bibfield  {journal} {\bibinfo  {journal} {Nature Communications}\ }\textbf {\bibinfo {volume} {11}},\ \bibinfo {pages} {1111} (\bibinfo {year} {2020}{\natexlab{a}})}\BibitemShut {NoStop}%
\bibitem [{\citenamefont {Li}\ \emph {et~al.}(2020{\natexlab{b}})\citenamefont {Li}, \citenamefont {Bachus}, \citenamefont {Deng}, \citenamefont {Schmidt}, \citenamefont {Thoma}, \citenamefont {Hutanu}, \citenamefont {Tokiwa}, \citenamefont {Tsirlin},\ and\ \citenamefont {Gegenwart}}]{Li2020PartialUUD}%
  \BibitemOpen
  \bibfield  {author} {\bibinfo {author} {\bibfnamefont {Y.}~\bibnamefont {Li}}, \bibinfo {author} {\bibfnamefont {S.}~\bibnamefont {Bachus}}, \bibinfo {author} {\bibfnamefont {H.}~\bibnamefont {Deng}}, \bibinfo {author} {\bibfnamefont {W.}~\bibnamefont {Schmidt}}, \bibinfo {author} {\bibfnamefont {H.}~\bibnamefont {Thoma}}, \bibinfo {author} {\bibfnamefont {V.}~\bibnamefont {Hutanu}}, \bibinfo {author} {\bibfnamefont {Y.}~\bibnamefont {Tokiwa}}, \bibinfo {author} {\bibfnamefont {A.~A.}\ \bibnamefont {Tsirlin}}, \ and\ \bibinfo {author} {\bibfnamefont {P.}~\bibnamefont {Gegenwart}},\ }\href {\doibase 10.1103/PhysRevX.10.011007} {\bibfield  {journal} {\bibinfo  {journal} {Physical Review X}\ }\textbf {\bibinfo {volume} {10}},\ \bibinfo {pages} {011007} (\bibinfo {year} {2020}{\natexlab{b}})}\BibitemShut {NoStop}%
\bibitem [{\citenamefont {Gallegos}\ \emph {et~al.}(2025)\citenamefont {Gallegos}, \citenamefont {Jiang}, \citenamefont {White},\ and\ \citenamefont {Chernyshev}}]{Gallegos2025EasyAxis}%
  \BibitemOpen
  \bibfield  {author} {\bibinfo {author} {\bibfnamefont {C.~A.}\ \bibnamefont {Gallegos}}, \bibinfo {author} {\bibfnamefont {S.}~\bibnamefont {Jiang}}, \bibinfo {author} {\bibfnamefont {S.~R.}\ \bibnamefont {White}}, \ and\ \bibinfo {author} {\bibfnamefont {A.~L.}\ \bibnamefont {Chernyshev}},\ }\href {\doibase 10.1103/PhysRevLett.134.196702} {\bibfield  {journal} {\bibinfo  {journal} {Physical Review Letters}\ }\textbf {\bibinfo {volume} {134}},\ \bibinfo {pages} {196702} (\bibinfo {year} {2025})}\BibitemShut {NoStop}%
\bibitem [{\citenamefont {Mann}\ \emph {et~al.}(2025)\citenamefont {Mann}, \citenamefont {Oehlgrien}, \citenamefont {Jaworowski}, \citenamefont {Calaj{\'o}}, \citenamefont {Marino}, \citenamefont {Choi},\ and\ \citenamefont {Chang}}]{Mann2025CavitySpinLiquids}%
  \BibitemOpen
  \bibfield  {author} {\bibinfo {author} {\bibfnamefont {C.-R.}\ \bibnamefont {Mann}}, \bibinfo {author} {\bibfnamefont {M.~A.}\ \bibnamefont {Oehlgrien}}, \bibinfo {author} {\bibfnamefont {B.}~\bibnamefont {Jaworowski}}, \bibinfo {author} {\bibfnamefont {G.}~\bibnamefont {Calaj{\'o}}}, \bibinfo {author} {\bibfnamefont {J.}~\bibnamefont {Marino}}, \bibinfo {author} {\bibfnamefont {K.~S.}\ \bibnamefont {Choi}}, \ and\ \bibinfo {author} {\bibfnamefont {D.~E.}\ \bibnamefont {Chang}},\ }\href {\doibase 10.48550/arXiv.2512.05630} {\enquote {\bibinfo {title} {Squeezing classical antiferromagnets into quantum spin liquids via global cavity fluctuations},}\ } (\bibinfo {year} {2025}),\ \Eprint {http://arxiv.org/abs/2512.05630} {arXiv:2512.05630 [quant-ph]} \BibitemShut {NoStop}%
\bibitem [{\citenamefont {Zhou}\ \emph {et~al.}(2023)\citenamefont {Zhou}, \citenamefont {Liu}, \citenamefont {Liu}, \citenamefont {Yan}, \citenamefont {Chen},\ and\ \citenamefont {Zhang}}]{Zhou2023QuantumTricriticality}%
  \BibitemOpen
  \bibfield  {author} {\bibinfo {author} {\bibfnamefont {Z.}~\bibnamefont {Zhou}}, \bibinfo {author} {\bibfnamefont {C.}~\bibnamefont {Liu}}, \bibinfo {author} {\bibfnamefont {D.-X.}\ \bibnamefont {Liu}}, \bibinfo {author} {\bibfnamefont {Z.}~\bibnamefont {Yan}}, \bibinfo {author} {\bibfnamefont {Y.}~\bibnamefont {Chen}}, \ and\ \bibinfo {author} {\bibfnamefont {X.-F.}\ \bibnamefont {Zhang}},\ }\href {\doibase 10.21468/SciPostPhys.14.3.037} {\bibfield  {journal} {\bibinfo  {journal} {SciPost Physics}\ }\textbf {\bibinfo {volume} {14}},\ \bibinfo {pages} {037} (\bibinfo {year} {2023})}\BibitemShut {NoStop}%
\bibitem [{\citenamefont {Moessner}\ \emph {et~al.}(2000)\citenamefont {Moessner}, \citenamefont {Sondhi},\ and\ \citenamefont {Chandra}}]{Moessner2000FrustratedIsing}%
  \BibitemOpen
  \bibfield  {author} {\bibinfo {author} {\bibfnamefont {R.}~\bibnamefont {Moessner}}, \bibinfo {author} {\bibfnamefont {S.~L.}\ \bibnamefont {Sondhi}}, \ and\ \bibinfo {author} {\bibfnamefont {P.}~\bibnamefont {Chandra}},\ }\href {\doibase 10.1103/PhysRevLett.84.4457} {\bibfield  {journal} {\bibinfo  {journal} {Physical Review Letters}\ }\textbf {\bibinfo {volume} {84}},\ \bibinfo {pages} {4457} (\bibinfo {year} {2000})}\BibitemShut {NoStop}%
\bibitem [{\citenamefont {Wannier}(1950)}]{Wannier1950TriangularIsing}%
  \BibitemOpen
  \bibfield  {author} {\bibinfo {author} {\bibfnamefont {G.~H.}\ \bibnamefont {Wannier}},\ }\href {\doibase 10.1103/PhysRev.79.357} {\bibfield  {journal} {\bibinfo  {journal} {Physical Review}\ }\textbf {\bibinfo {volume} {79}},\ \bibinfo {pages} {357} (\bibinfo {year} {1950})}\BibitemShut {NoStop}%
\bibitem [{\citenamefont {Stephenson}(1964)}]{Stephenson1964TriangularCorrelations}%
  \BibitemOpen
  \bibfield  {author} {\bibinfo {author} {\bibfnamefont {J.}~\bibnamefont {Stephenson}},\ }\href {\doibase 10.1063/1.1704202} {\bibfield  {journal} {\bibinfo  {journal} {Journal of Mathematical Physics}\ }\textbf {\bibinfo {volume} {5}},\ \bibinfo {pages} {1009} (\bibinfo {year} {1964})}\BibitemShut {NoStop}%
\bibitem [{\citenamefont {Stephenson}(1970)}]{Stephenson1970TriangularAntiferromagnet}%
  \BibitemOpen
  \bibfield  {author} {\bibinfo {author} {\bibfnamefont {J.}~\bibnamefont {Stephenson}},\ }\href {\doibase 10.1063/1.1665154} {\bibfield  {journal} {\bibinfo  {journal} {Journal of Mathematical Physics}\ }\textbf {\bibinfo {volume} {11}},\ \bibinfo {pages} {413} (\bibinfo {year} {1970})}\BibitemShut {NoStop}%
\bibitem [{\citenamefont {Korshunov}(2012)}]{Korshunov2012FiniteTemperature}%
  \BibitemOpen
  \bibfield  {author} {\bibinfo {author} {\bibfnamefont {S.~E.}\ \bibnamefont {Korshunov}},\ }\href {\doibase 10.1103/PhysRevB.86.014429} {\bibfield  {journal} {\bibinfo  {journal} {Physical Review B}\ }\textbf {\bibinfo {volume} {86}},\ \bibinfo {pages} {014429} (\bibinfo {year} {2012})}\BibitemShut {NoStop}%
\bibitem [{\citenamefont {Malakis}\ \emph {et~al.}(2007)\citenamefont {Malakis}, \citenamefont {Fytas},\ and\ \citenamefont {Kalozoumis}}]{Malakis2007FirstOrder}%
  \BibitemOpen
  \bibfield  {author} {\bibinfo {author} {\bibfnamefont {A.}~\bibnamefont {Malakis}}, \bibinfo {author} {\bibfnamefont {N.~G.}\ \bibnamefont {Fytas}}, \ and\ \bibinfo {author} {\bibfnamefont {P.}~\bibnamefont {Kalozoumis}},\ }\href {\doibase 10.1016/j.physa.2007.04.051} {\bibfield  {journal} {\bibinfo  {journal} {Physica A: Statistical Mechanics and its Applications}\ }\textbf {\bibinfo {volume} {383}},\ \bibinfo {pages} {351} (\bibinfo {year} {2007})}\BibitemShut {NoStop}%
\bibitem [{\citenamefont {Korshunov}(2005)}]{Korshunov2005StripeDisordering}%
  \BibitemOpen
  \bibfield  {author} {\bibinfo {author} {\bibfnamefont {S.~E.}\ \bibnamefont {Korshunov}},\ }\href {\doibase 10.1103/PhysRevB.72.144417} {\bibfield  {journal} {\bibinfo  {journal} {Physical Review B}\ }\textbf {\bibinfo {volume} {72}},\ \bibinfo {pages} {144417} (\bibinfo {year} {2005})}\BibitemShut {NoStop}%
\bibitem [{\citenamefont {Suzuki}\ \emph {et~al.}(1977)\citenamefont {Suzuki}, \citenamefont {Miyashita},\ and\ \citenamefont {Kuroda}}]{SuzukiMiyashitaKuroda1977QMC}%
  \BibitemOpen
  \bibfield  {author} {\bibinfo {author} {\bibfnamefont {M.}~\bibnamefont {Suzuki}}, \bibinfo {author} {\bibfnamefont {S.}~\bibnamefont {Miyashita}}, \ and\ \bibinfo {author} {\bibfnamefont {A.}~\bibnamefont {Kuroda}},\ }\href {\doibase 10.1143/PTP.58.1377} {\bibfield  {journal} {\bibinfo  {journal} {Progress of Theoretical Physics}\ }\textbf {\bibinfo {volume} {58}},\ \bibinfo {pages} {1377} (\bibinfo {year} {1977})}\BibitemShut {NoStop}%
\bibitem [{\citenamefont {Beard}\ and\ \citenamefont {Wiese}(1996)}]{BeardWiese1996ContinuousTime}%
  \BibitemOpen
  \bibfield  {author} {\bibinfo {author} {\bibfnamefont {B.~B.}\ \bibnamefont {Beard}}\ and\ \bibinfo {author} {\bibfnamefont {U.-J.}\ \bibnamefont {Wiese}},\ }\href {\doibase 10.1103/PhysRevLett.77.5130} {\bibfield  {journal} {\bibinfo  {journal} {Physical Review Letters}\ }\textbf {\bibinfo {volume} {77}},\ \bibinfo {pages} {5130} (\bibinfo {year} {1996})}\BibitemShut {NoStop}%
\bibitem [{\citenamefont {Prokof'ev}\ \emph {et~al.}(1998)\citenamefont {Prokof'ev}, \citenamefont {Svistunov},\ and\ \citenamefont {Tupitsyn}}]{ProkofevSvistunovTupitsyn1998ContinuousWorldline}%
  \BibitemOpen
  \bibfield  {author} {\bibinfo {author} {\bibfnamefont {N.~V.}\ \bibnamefont {Prokof'ev}}, \bibinfo {author} {\bibfnamefont {B.~V.}\ \bibnamefont {Svistunov}}, \ and\ \bibinfo {author} {\bibfnamefont {I.~S.}\ \bibnamefont {Tupitsyn}},\ }\href {\doibase 10.1134/1.558661} {\bibfield  {journal} {\bibinfo  {journal} {Journal of Experimental and Theoretical Physics}\ }\textbf {\bibinfo {volume} {87}},\ \bibinfo {pages} {310} (\bibinfo {year} {1998})}\BibitemShut {NoStop}%
\bibitem [{\citenamefont {Kawashima}\ and\ \citenamefont {Harada}(2004)}]{KawashimaHarada2004WorldLineReview}%
  \BibitemOpen
  \bibfield  {author} {\bibinfo {author} {\bibfnamefont {N.}~\bibnamefont {Kawashima}}\ and\ \bibinfo {author} {\bibfnamefont {K.}~\bibnamefont {Harada}},\ }\href {\doibase 10.1143/JPSJ.73.1379} {\bibfield  {journal} {\bibinfo  {journal} {Journal of the Physical Society of Japan}\ }\textbf {\bibinfo {volume} {73}},\ \bibinfo {pages} {1379} (\bibinfo {year} {2004})}\BibitemShut {NoStop}%
\bibitem [{\citenamefont {Rieger}\ and\ \citenamefont {Kawashima}(1999)}]{RiegerKawashima1999ContinuousTime}%
  \BibitemOpen
  \bibfield  {author} {\bibinfo {author} {\bibfnamefont {H.}~\bibnamefont {Rieger}}\ and\ \bibinfo {author} {\bibfnamefont {N.}~\bibnamefont {Kawashima}},\ }\href {\doibase 10.1007/s100510050761} {\bibfield  {journal} {\bibinfo  {journal} {The European Physical Journal B}\ }\textbf {\bibinfo {volume} {9}},\ \bibinfo {pages} {233} (\bibinfo {year} {1999})}\BibitemShut {NoStop}%
\bibitem [{\citenamefont {Hotta}\ \emph {et~al.}(2023)\citenamefont {Hotta}, \citenamefont {Yoshida},\ and\ \citenamefont {Harada}}]{Hotta2023QuantumCriticalDynamics}%
  \BibitemOpen
  \bibfield  {author} {\bibinfo {author} {\bibfnamefont {C.}~\bibnamefont {Hotta}}, \bibinfo {author} {\bibfnamefont {T.}~\bibnamefont {Yoshida}}, \ and\ \bibinfo {author} {\bibfnamefont {K.}~\bibnamefont {Harada}},\ }\href {\doibase 10.1103/PhysRevResearch.5.013186} {\bibfield  {journal} {\bibinfo  {journal} {Physical Review Research}\ }\textbf {\bibinfo {volume} {5}},\ \bibinfo {pages} {013186} (\bibinfo {year} {2023})}\BibitemShut {NoStop}%
\bibitem [{\citenamefont {Anderson}(1951)}]{Anderson1951EnergyBounds}%
  \BibitemOpen
  \bibfield  {author} {\bibinfo {author} {\bibfnamefont {P.~W.}\ \bibnamefont {Anderson}},\ }\href {\doibase 10.1103/PhysRev.83.1260} {\bibfield  {journal} {\bibinfo  {journal} {Physical Review}\ }\textbf {\bibinfo {volume} {83}},\ \bibinfo {pages} {1260} (\bibinfo {year} {1951})}\BibitemShut {NoStop}%
\bibitem [{\citenamefont {Kr{\'a}nitz}\ and\ \citenamefont {Penc}(2026)}]{KranitzPenc2026AndersonBounds}%
  \BibitemOpen
  \bibfield  {author} {\bibinfo {author} {\bibfnamefont {P.}~\bibnamefont {Kr{\'a}nitz}}\ and\ \bibinfo {author} {\bibfnamefont {K.}~\bibnamefont {Penc}},\ }\href {\doibase 10.1515/zna-2026-0009} {\bibfield  {journal} {\bibinfo  {journal} {Zeitschrift f{\"u}r Naturforschung A}\ }\textbf {\bibinfo {volume} {81}},\ \bibinfo {pages} {373} (\bibinfo {year} {2026})}\BibitemShut {NoStop}%
\bibitem [{\citenamefont {Bethe}(1931)}]{Bethe1931}%
  \BibitemOpen
  \bibfield  {author} {\bibinfo {author} {\bibfnamefont {H.~A.}\ \bibnamefont {Bethe}},\ }\href {\doibase 10.1007/BF01341708} {\bibfield  {journal} {\bibinfo  {journal} {Zeitschrift f{\"u}r Physik}\ }\textbf {\bibinfo {volume} {71}},\ \bibinfo {pages} {205} (\bibinfo {year} {1931})}\BibitemShut {NoStop}%
\bibitem [{\citenamefont {Yang}\ and\ \citenamefont {Yang}(1966)}]{YangYang1966XXZ}%
  \BibitemOpen
  \bibfield  {author} {\bibinfo {author} {\bibfnamefont {C.~N.}\ \bibnamefont {Yang}}\ and\ \bibinfo {author} {\bibfnamefont {C.~P.}\ \bibnamefont {Yang}},\ }\href {\doibase 10.1103/PhysRev.150.327} {\bibfield  {journal} {\bibinfo  {journal} {Physical Review}\ }\textbf {\bibinfo {volume} {150}},\ \bibinfo {pages} {327} (\bibinfo {year} {1966})}\BibitemShut {NoStop}%
\bibitem [{\citenamefont {Hotta}(2026)}]{Hotta2026}%
  \BibitemOpen
  \bibfield  {author} {\bibinfo {author} {\bibfnamefont {C.}~\bibnamefont {Hotta}},\ }\href {\doibase 10.1515/zna-2025-0392} {\bibfield  {journal} {\bibinfo  {journal} {Zeitschrift f{\"u}r Naturforschung A}\ }\textbf {\bibinfo {volume} {81}},\ \bibinfo {pages} {489} (\bibinfo {year} {2026})}\BibitemShut {NoStop}%
\bibitem [{\citenamefont {Rokhsar}\ and\ \citenamefont {Kivelson}(1988)}]{RokhsarKivelson1988}%
  \BibitemOpen
  \bibfield  {author} {\bibinfo {author} {\bibfnamefont {D.~S.}\ \bibnamefont {Rokhsar}}\ and\ \bibinfo {author} {\bibfnamefont {S.~A.}\ \bibnamefont {Kivelson}},\ }\href {\doibase 10.1103/PhysRevLett.61.2376} {\bibfield  {journal} {\bibinfo  {journal} {Physical Review Letters}\ }\textbf {\bibinfo {volume} {61}},\ \bibinfo {pages} {2376} (\bibinfo {year} {1988})}\BibitemShut {NoStop}%
\bibitem [{\citenamefont {Schlittler}\ \emph {et~al.}(2015)\citenamefont {Schlittler}, \citenamefont {Barthel}, \citenamefont {Misguich}, \citenamefont {Vidal},\ and\ \citenamefont {Mosseri}}]{Schlittler2015ExtendedQDM}%
  \BibitemOpen
  \bibfield  {author} {\bibinfo {author} {\bibfnamefont {T.}~\bibnamefont {Schlittler}}, \bibinfo {author} {\bibfnamefont {T.}~\bibnamefont {Barthel}}, \bibinfo {author} {\bibfnamefont {G.}~\bibnamefont {Misguich}}, \bibinfo {author} {\bibfnamefont {J.}~\bibnamefont {Vidal}}, \ and\ \bibinfo {author} {\bibfnamefont {R.}~\bibnamefont {Mosseri}},\ }\href {\doibase 10.1103/PhysRevLett.115.217202} {\bibfield  {journal} {\bibinfo  {journal} {Physical Review Letters}\ }\textbf {\bibinfo {volume} {115}},\ \bibinfo {pages} {217202} (\bibinfo {year} {2015})}\BibitemShut {NoStop}%
\bibitem [{\citenamefont {Zhou}\ \emph {et~al.}(2021)\citenamefont {Zhou}, \citenamefont {Yan}, \citenamefont {Liu}, \citenamefont {Chen},\ and\ \citenamefont {Zhang}}]{Zhou2021EmergentRK}%
  \BibitemOpen
  \bibfield  {author} {\bibinfo {author} {\bibfnamefont {Z.}~\bibnamefont {Zhou}}, \bibinfo {author} {\bibfnamefont {Z.}~\bibnamefont {Yan}}, \bibinfo {author} {\bibfnamefont {C.}~\bibnamefont {Liu}}, \bibinfo {author} {\bibfnamefont {Y.}~\bibnamefont {Chen}}, \ and\ \bibinfo {author} {\bibfnamefont {X.-F.}\ \bibnamefont {Zhang}},\ }\href {\doibase 10.48550/arXiv.2106.05518} {\enquote {\bibinfo {title} {Emergent {Rokhsar--Kivelson} point in realistic quantum {Ising} models},}\ } (\bibinfo {year} {2021}),\ \Eprint {http://arxiv.org/abs/2106.05518} {arXiv:2106.05518 [cond-mat.str-el]} \BibitemShut {NoStop}%
\end{thebibliography}%
\end{document}